\documentclass[10pt,conference]{IEEEtran}
\IEEEoverridecommandlockouts

\AtBeginDocument{%
  }

\usepackage{amsmath}
\usepackage{amssymb}
\usepackage{booktabs}
\usepackage{cite}
\usepackage{graphicx}
\usepackage{ifthen}
\usepackage{url}
\usepackage[table]{xcolor}
\usepackage{tikz}
\usetikzlibrary{arrows.meta, positioning, fit,calc}
\usepackage{fontawesome5}
\usepackage[most]{tcolorbox}

\usepackage{enumitem}
\setlist[itemize]{leftmargin=*}

\providecommand{\Description}[1]{}

\definecolor{rembox}{HTML}{F6F0FC}
\definecolor{rembord}{HTML}{7050A8}

\newtcolorbox{rqanswerbox}{
  enhanced,
  colback=rembox,
  colframe=rembord,
  boxrule=0.5pt,
  arc=3pt,
  left=4pt,
  right=4pt,
  top=3pt,
  bottom=3pt
}

\newcommand{\rqone}{\textbf{RQ1:} \textit{\textbf{How accurately does RAGLynx evaluate RAG system outputs compared to existing evaluation frameworks?}}}

\newcommand{\rqtwo}{\textbf{RQ2:} \textit{\textbf{What diagnostic information do semantic and lexical signals provide, how do targeted interventions affect end-user utility, and does diagnosis-guided intervention selection outperform fixed or random allocation?}}}

\newcommand{\rqthree}{\textbf{RQ3:} \textit{\textbf{How well do RAGLynx and its optimization rules transfer to RAG systems over software engineering artifacts, including unseen documents and repositories?}}}

\begin{document}

\title{Validate the Evaluator Before You Optimize: Scenario-Aware Diagnosis and Intervention for RAG-Based Software Systems}
\author{%
\IEEEauthorblockN{Junyu Huo\IEEEauthorrefmark{1}}
\IEEEauthorblockA{\textit{University of Calgary}\\
Calgary, AB, Canada\\
junyu.huo@ucalgary.ca}
\and
\IEEEauthorblockN{Ziad Hamed\IEEEauthorrefmark{1}}
\IEEEauthorblockA{\textit{University of Calgary}\\
Calgary, AB, Canada\\
ziad.hamed@ucalgary.ca}
\and
\IEEEauthorblockN{Armstrong Foundjem}
\IEEEauthorblockA{\textit{Polytechnique Montr\'{e}al}\\
Montr\'{e}al, QC, Canada\\
a.foundjem@polymtl.ca}
\and
\IEEEauthorblockN{Foutse Khomh}
\IEEEauthorblockA{\textit{Polytechnique Montr\'{e}al}\\
Montr\'{e}al, QC, Canada\\
foutse.khomh@polymtl.ca}
\thanks{\IEEEauthorrefmark{1}Equal contribution.}
}

\maketitle

\begin{abstract}
Retrieval-Augmented Generation (RAG) is increasingly embedded in software engineering (SE) tools, yet the evaluators used to assess these systems are rarely validated themselves and seldom provide actionable guidance for developers. We present \textbf{RAGLynx}, a quality-assurance framework combining scenario-driven benchmarking, a calibrated semantic evaluator, a semantic--lexical diagnostic layer, and an intervention recommender. In a controlled meta-evaluation on 300 QA pairs adjudicated by a human-calibrated LLM judge ($\kappa=0.88$), the RAGLynx evaluator achieves 90.7\% correctness compared to 66.3\% for RAGChecker and 46.0\% for RAGAS, with the largest gains on multiple-choice and unanswerable queries. Blind validation indicates that semantic--lexical divergence primarily reflects response-format and length mismatches rather than hallucination (AUC 0.35 against judge-defined errors), so we treat it as a format-level diagnostic. A 1,200-rating blind utility study reveals scenario-dependent intervention effects, with semantic chunking yielding the highest average gain (+0.129 utility). On 120 unseen failures, diagnosis-guided intervention selection improves mean utility (+0.961) over the best fixed intervention (+0.314, $p<0.001$), though its advantage over random selection is not statistically significant ($p=0.149$). Finally, a frozen optimized pipeline evaluated on held-out SE documents raises answer correctness from 53.3\% to 72.0\% and reduces confident hallucinations from 12.7\% to 5.3\%, with cross-repository evaluation indicating partial transfer (65.0\% correctness). Together, these findings move RAG evaluation from passive score reporting toward a calibrated, diagnosis-guided software quality-assurance workflow.
\end{abstract}

\section{Introduction}
\label{sec:intro}
Large language models (LLMs) are increasingly integrated into software systems for question answering, documentation search, and developer assistance~\cite{stackrag2024,tantithamthavorn2025ragva}. Retrieval-Augmented Generation (RAG)~\cite{lewis2020retrieval} grounds such systems in external evidence, but ensuring their reliability remains challenging: performance depends on interacting components (chunking, retrieval, prompt construction, generation), and failures such as irrelevant retrieval, incomplete context, or hallucinated answers lead to faulty decisions in knowledge-intensive domains~\cite{sporsem2025ragrequirements,barnett2024seven}.

Consider a developer who asks an AI assistant: \textit{``Which authentication package version is compatible with Django~4.2?''} The system retrieves the correct documentation but returns a wrong version, because the model's eighteen-month-old training prior overrides the retrieved evidence. The response is fluent, specific, and wrong. This \emph{parametric hallucination} is a known failure mode of RAG~\cite{lewis2020retrieval,longpre2021entity} in SE contexts~\cite{stackrag2024,tantithamthavorn2025ragva} and is invisible to evaluators that do not check it. RAG now underpins developer assistants, documentation bots, onboarding tools, and IDE copilots~\cite{gao2023rag,stackrag2024,tantithamthavorn2025ragva,yang2025ragcode}, yet RAG pipelines are fragile composites whose failures compound silently along the ingestion--chunking--retrieval--generation chain~\cite{barnett2024seven}. At deployment scale manual verification is infeasible, so automated quality assurance (\textbf{QA}) is a prerequisite for responsible SE deployment. Three problems stand in the way.

\textbf{Problem~1: Failure modes are opaque and interdependent.} A hallucinated API version is indistinguishable from a correct one at the surface level, and failures propagate across components: poor chunking degrades retrieval precision, irrelevant context misleads generation, and strong model priors override correct documents~\cite{gao2023rag,longpre2021entity}. Response fluency reveals none of this.

\textbf{Problem~2: Existing evaluators require validation before use.} Under our RQ1 protocol, RAGAS~\cite{ragas2023} achieves only 46.0\% evaluator correctness, falling to 11.7\% on unanswerable and 16.7\% on multiple-choice queries. RAGChecker~\cite{ragchecker2024} performs better on structured selection (90.0\%) but struggles with abstention (33.3\%). Teams that rely on unvalidated evaluators risk optimizing toward misleading quality signals.

\textbf{Problem~3: Evaluation without diagnosis is insufficient.} Even a reliable evaluator reporting 72\% correctness does not say \emph{why} the system fails, which component is responsible, or which fix to apply first. BLEU and ROUGE have no diagnostic structure~\cite{papineni2002bleu,lin2004rouge}, and LLM-based evaluators offer aggregate judgments without a systematic path from measurement to improvement~\cite{ragprobe2024,ragxplain2025}. Practitioners fall back on ad hoc, costly, and irreproducible experimentation.

We propose \textbf{RAGLynx}, a QA framework for reliable evaluation, diagnosis, and optimization of RAG-based software systems. RAGLynx first validates its scenario-aware semantic evaluator, then characterizes what lexical signals add to it, and finally maps diagnosed failure categories to targeted interventions. We assess intervention effects through a blind paired utility study, test per-case recommendation against random and fixed allocation on unseen failures, and evaluate SE transfer under a held-out protocol.

\noindent We answer the following research questions (RQs):
\begin{itemize}
  \item \rqone
  \item \rqtwo
  \item \rqthree
\end{itemize}

\noindent\textbf{The contributions of this paper are as follows:}
\begin{itemize}
    \item \textbf{A reliability-first meta-evaluation methodology} for validating automated RAG evaluators through controlled benchmarking and human-calibrated adjudication.
    \item \textbf{A diagnosis-to-intervention framework} that characterizes the limits of semantic--lexical divergence (a format signal, not a hallucination detector), identifies scenario-specific intervention effects through blind paired evaluation, and shows that diagnosis-guided selection improves utility over a fixed best-practice intervention on 120 unseen failures. Its advantage over random allocation is not statistically significant.
    \item \textbf{A software engineering RAG benchmark and held-out evaluation} built from 50 open-source repositories, with a document-level development/test split, frozen optimization rules, independent human correctness ratings, and a cross-repository check on 10 unseen repositories that separates development-stage gains from generalization evidence.
\end{itemize}

\noindent The remainder of this paper presents background (\S\ref{sec:background}), related work (\S\ref{sec:related}), methodology (\S\ref{sec:methodology}), results (\S\ref{sec:results}), discussion (\S\ref{sec:discussion}), implications (\S\ref{sec:implications}), threats to validity (\S\ref{sec:threats}), and conclusions (\S\ref{sec:conclusion}).

\section{Background}
\label{sec:background}

\textbf{Retrieval-Augmented Generation (RAG).}
RAG enhances LLMs by retrieving external knowledge at inference time, reducing hallucinations and outdated responses~\cite{lewis2020retrieval,mallen2022not,Ji2023hallucination}. A typical pipeline consists of document ingestion, indexing, retrieval, and generation~\cite{lewis2020retrieval,gao2023rag}. Recent extensions add query rewriting, re-ranking, adaptive retrieval, and modular architectures~\cite{ma2023queryrewrite,asai2023selfrag,yan2024crag}. Because retrieval quality depends on document segmentation, chunking strategies significantly influence downstream performance~\cite{chen2024longembed,raptor2024}.

\textbf{RAG in Software Engineering.}
RAG is increasingly adopted for code generation, program repair, repository search, documentation assistance, and developer support~\cite{yang2025ragcode,wang2023rapgen,stackrag2024,tantithamthavorn2025ragva}. Unlike general-domain applications, software repositories contain heterogeneous artifacts (source code, documentation, logs, configuration), exhibit strong version dependencies, and contain many highly similar fragments, which makes retrieval failures hard to detect and diagnose.

\textbf{Hallucinations in RAG.}
RAG systems may produce intrinsic hallucinations (contradicting retrieved evidence), extrinsic hallucinations (unsupported information), or parametric hallucinations, where model priors override retrieved context~\cite{Ji2023hallucination,huang2023survey_halluc,longpre2021entity}. In SE, outdated or incorrect answers can propagate into development decisions.

\section{Related Work}
\label{sec:related}

\textbf{RAG evaluation frameworks.}
Early QA evaluation relied on lexical metrics such as BLEU, ROUGE, and EM/F1~\cite{papineni2002bleu,lin2004rouge,rajpurkar2016squad_v1,rajpurkar2018squad}; semantic metrics such as BERTScore~\cite{zhang2020bertscore} improved robustness to paraphrase but remain insensitive to groundedness. RAG-specific evaluators include RAGAS~\cite{ragas2023} (reference-free faithfulness and context precision/recall), ARES~\cite{ares2023} (learned evaluators with uncertainty estimation), and RAGChecker~\cite{ragchecker2024} (claim-level verification). RAGProbe~\cite{ragprobe2024}, RAGXplain~\cite{ragxplain2025}, RECALL~\cite{liu2023recall}, CRUD-RAG~\cite{lyu2024crudrag}, and TruLens~\cite{trulens2023} improve stress testing, explainability, monitoring, or retrieval evaluation. However, these approaches generally assume evaluator correctness, provide limited diagnostic guidance, and do not connect evaluation outcomes to validated optimization strategies.

\textbf{Hallucination detection and LLM-as-judge.}
Hallucination detection has been studied through NLI-based verification~\cite{kryscinski2020factcc,laban2022summac}, self-consistency~\cite{manakul2023selfcheckgpt}, atomic fact verification~\cite{min2023factscore}, and benchmarks such as HaluEval~\cite{li2023halueval}. LLM judges agree strongly with humans~\cite{zheng2023llm_judge} but are susceptible to verbosity bias, position bias, and prompt sensitivity~\cite{dubois2024length,wang2023large_position,sclar2023quantifying}; abstention is a distinct, under-evaluated behavior~\cite{wen2025knowyourlimits,madhusudhan2025abstention}. RAGLynx validates evaluator reliability through human-calibrated meta-evaluation \emph{before} using its signals for diagnosis and optimization.

\textbf{QA for RAG-based software systems.}
QA techniques for AI systems include neural testing~\cite{pei2017deepxplore}, experiment tracking~\cite{zaharia2018mlflow}, and broad benchmarks such as BIG-Bench and HELM~\cite{srivastava2022bigbench,liang2022helm}; in SE, LLMs support code generation, repair, and repository reasoning~\cite{chen2021copilot,feng2020codebert,li2022alphacode,swebench}. RAG adds retrieval--generation dependencies that require end-to-end QA, which RAGLynx addresses by treating scenario-based evaluation as systematic testing and diagnostics as a guide to repair.

\section{Methodology}\label{sec:methodology}
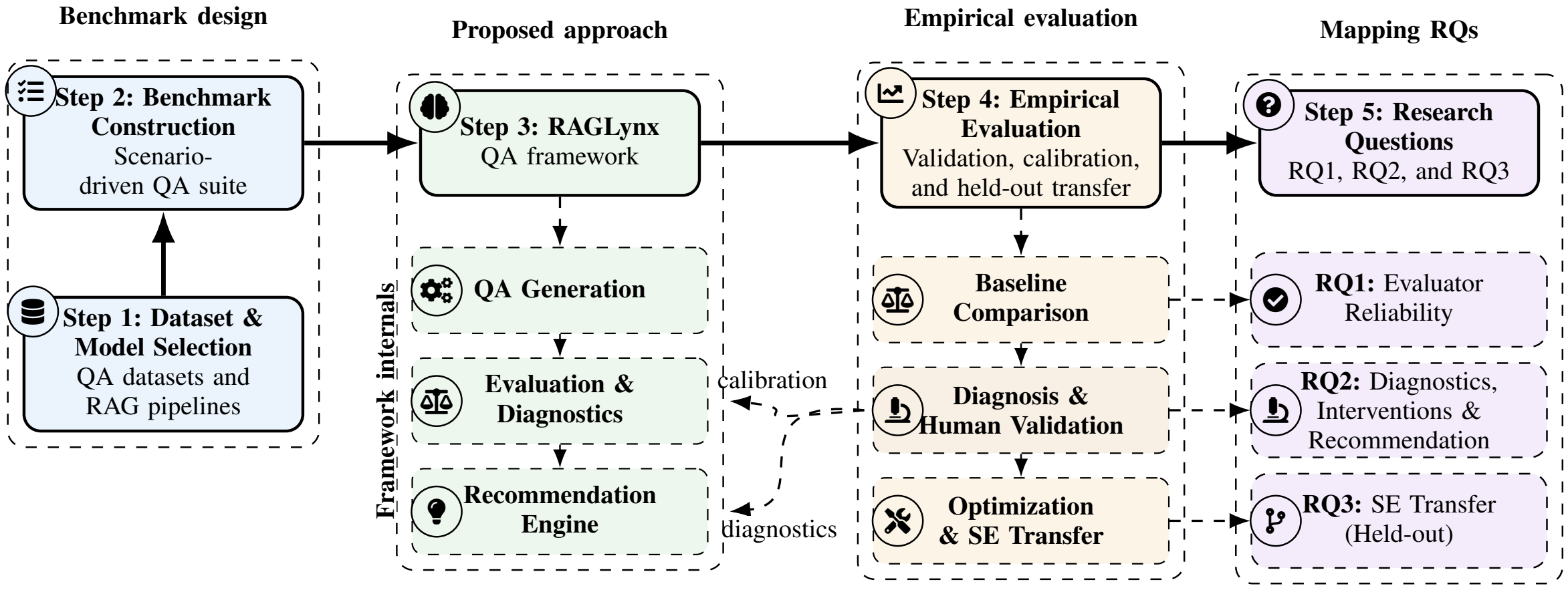
\begin{figure*}[!ht]
\centering
\resizebox{0.85\textwidth}{!}{%
\begin{tikzpicture}[
    x=0.88cm,y=0.88cm,
    font=\scriptsize,
    >=Latex,
    mainbox/.style={draw, rounded corners=1.6mm, align=center, inner sep=3pt,
        minimum height=1.0cm, text width=2.45cm, line width=0.8pt},
    subdash/.style={draw, dashed, rounded corners=1.1mm, align=center, inner ysep=0.9pt, inner xsep=3.6mm,
        minimum height=0.82cm, text width=2.1cm, line width=0.4pt},
    rqdash/.style={draw, dashed, rounded corners=1.6mm, align=center, inner ysep=1.5pt, inner xsep=3.6mm,
        minimum height=0.9cm, text width=2.1cm, line width=0.45pt, font=\bfseries\scriptsize},
    arrow/.style={->, semithick,line width=1.25pt,font=\bfseries},
    arrowsub/.style={->, semithick,line width=0.45pt,font=\bfseries},
    fb/.style={->, dashed, semithick},
    group/.style={draw, dashed, rounded corners=1.6mm, inner sep=4pt, line width=0.45pt},
    grouplabel/.style={font=\bfseries\scriptsize, fill=white, inner sep=0.5pt},
    iconbadge/.style={circle, draw, line width=0.45pt, minimum size=4.8mm,
        inner sep=0pt, font=\scriptsize},
    setupicon/.style={iconbadge, fill=setupbg},
    frameworkicon/.style={iconbadge, fill=frameworkbg},
    evalicon/.style={iconbadge, fill=evalbg},
    humanicon/.style={iconbadge, fill=humanbg},
    rqicon/.style={iconbadge, fill=outbg}
]

\definecolor{setupbg}{RGB}{235,244,252}
\definecolor{frameworkbg}{RGB}{238,247,238}
\definecolor{evalbg}{RGB}{252,244,231}
\definecolor{humanbg}{RGB}{248,240,228}
\definecolor{outbg}{RGB}{244,236,251}

\node[mainbox, fill=setupbg] (datasets) at (0,-2.6) {%
\textbf{Step 1: Dataset \& Model Selection}\\
QA datasets and RAG pipelines};
\node[mainbox, fill=setupbg] (benchmark) at (0,-0.2) {%
\textbf{Step 2: Benchmark Construction}\\
Scenario-driven QA suite};
\draw[arrow] (datasets.north) -- (benchmark.south);

\node[mainbox, fill=frameworkbg] (rag) at (4.3,-0.2) {%
\textbf{Step 3: RAGLynx}\\
QA framework};
\node[mainbox, fill=evalbg] (eval) at (9.3,-0.2) {%
\textbf{Step 4: Empirical Evaluation}\\
Validation, calibration, and held-out transfer};
\node[mainbox, fill=outbg] (out) at (13.4,-0.2) {%
\textbf{Step 5: Research Questions}\\
RQ1, RQ2, and RQ3};
\draw[arrow] (benchmark.east) -- (rag.west);
\draw[arrow] (rag.east) -- (eval.west);
\draw[arrow] (eval.east) -- (out.west);

\node[subdash, fill=frameworkbg] (m1) at (4.3,-1.8) {\textbf{QA Generation}};
\node[subdash, fill=frameworkbg] (m2) at (4.3,-3.0) {\textbf{Evaluation \& Diagnostics}};
\node[subdash, fill=frameworkbg] (m3) at (4.3,-4.2) {\textbf{Recommendation Engine}};
\draw[fb] (rag.south) -- (m1.north);
\draw[arrowsub] (m1.south) -- (m2.north);
\draw[arrowsub] (m2.south) -- (m3.north);

\node[subdash, fill=evalbg] (e1) at (9.3,-1.9) {\textbf{Baseline Comparison}};
\node[subdash, fill=humanbg] (e2) at (9.3,-3.1) {\textbf{Diagnosis \& Human Validation}};
\node[subdash, fill=evalbg] (e3) at (9.3,-4.3) {\textbf{Optimization \& SE Transfer}};
\draw[fb] (eval.south) -- (e1.north);
\draw[arrowsub] (e1.south) -- (e2.north);
\draw[arrowsub] (e2.south) -- (e3.north);

\node[rqdash, fill=outbg] (rq1) at (13.4,-1.9) {RQ1: \textnormal{Evaluator Reliability}};
\node[rqdash, fill=outbg] (rq2) at (13.4,-3.1) {RQ2: \textnormal{Diagnostics, Interventions \& Recommendation}};
\node[rqdash, fill=outbg] (rq3) at (13.4,-4.3) {RQ3: \textnormal{SE Transfer (Held-out)}};
\draw[fb] (e1.east) -- (rq1.west);
\draw[fb] (e2.east) -- (rq2.west);
\draw[fb] (e3.east) -- (rq3.west);

\draw[fb]
([xshift=-0.8mm]e2.west) .. controls +(-1.5,0.15) and +(1.0,0.1) ..
node[midway, below=6mm, font=\scriptsize, fill=white, inner sep=1pt]{diagnostics}
([xshift=2.0mm]m3.east);
\draw[fb]
([xshift=-0.8mm]e2.west) .. controls +(-1.7,-0.15) and +(1.0,-0.1) ..
node[midway, above=2mm, font=\scriptsize, fill=white, inner sep=1pt]{calibration}
([xshift=2.0mm]m2.east);

\node[setupicon]     at ([xshift=1.0mm,yshift=-1.5mm]datasets.north west)  {\faDatabase};
\node[setupicon]     at ([xshift=0.8mm,yshift=-1.5mm]benchmark.north west) {\faTasks};
\node[frameworkicon] at ([xshift=1.5mm,yshift=-1.7mm]rag.north west)       {\faBrain};
\node[frameworkicon] at ([xshift=2.4mm]m1.west)        {\faCogs};
\node[frameworkicon] at ([xshift=2.4mm]m2.west)        {\faBalanceScale};
\node[frameworkicon] at ([xshift=2.4mm]m3.west)        {\faLightbulb};
\node[evalicon]      at ([xshift=1.0mm,yshift=-1.5mm]eval.north west)      {\faChartLine};
\node[evalicon]      at ([xshift=2.4mm]e1.west)        {\faBalanceScale};
\node[humanicon]     at ([xshift=2.4mm]e2.west)        {\faMicroscope};
\node[evalicon]      at ([xshift=2.4mm]e3.west)        {\faTools};
\node[rqicon]        at ([xshift=1.0mm,yshift=-1.5mm]out.north west)       {\faQuestionCircle};
\node[rqicon]        at ([xshift=2.4mm]rq1.west)       {\faCheckCircle};
\node[rqicon]        at ([xshift=2.4mm]rq2.west)       {\faMicroscope};
\node[rqicon]        at ([xshift=2.4mm]rq3.west)       {\faCodeBranch};

\node[group, fit=(datasets)(benchmark)] (gsetup) {};
\node[grouplabel] at ([yshift=4mm]gsetup.north) {Benchmark design};
\node[group, fit=(rag)(m1)(m2)(m3)] (gprop) {};
\node[grouplabel] at ([yshift=4mm]gprop.north) {Proposed approach};
\node[group, fit=(eval)(e1)(e2)(e3)] (gemp) {};
\node[grouplabel] at ([yshift=4mm]gemp.north) {Empirical evaluation};
\node[group, fit=(out)(rq1)(rq2)(rq3)] (gout) {};
\node[grouplabel] at ([yshift=4mm]gout.north) {Mapping RQs};
\node[grouplabel] at ([xshift=-2.5mm]$(m1.west)!0.5!(m3.west)$) {\rotatebox{90}{Framework internals}};

\end{tikzpicture}%
}
\Description{Overview of the RAGLynx methodology and research-question alignment. The workflow proceeds from dataset and model selection to benchmark construction, followed by the RAGLynx framework consisting of QA generation, semantic evaluation with lexical diagnostics, and a recommendation engine. Empirical evaluation includes baseline comparison, diagnosis and utility study with human validation, and a recommendation test with software engineering transfer. The outputs map to three research questions: evaluator reliability, diagnostic signals with interventions and recommendation, and held-out software engineering transfer. Feedback loops connect diagnosis to evaluation and recommendation components for calibration and improvement.}
\caption{\textbf{RAGLynx methodology and research-question alignment.}
The study begins with dataset and model selection, followed by construction of a scenario-driven QA benchmark. RAGLynx combines QA generation, semantic evaluation with lexical diagnostics, and an intervention recommender. Empirical evaluation proceeds through baseline comparison (RQ1), a diagnosis, blind-utility, and human-validation stage with stratified ground-truth calibration (RQ2), and a recommendation test with held-out SE transfer (RQ2--RQ3).}
\label{fig:raglynx_methodology}
\end{figure*}

\subsection{Overview}
We evaluate \textbf{RAGLynx}, a hybrid QA framework for RAG systems, through a five-step empirical pipeline: (1) dataset and model selection, (2) benchmark construction, (3) framework instantiation, (4) empirical evaluation, and (5) RQ-driven analysis. Figure~\ref{fig:raglynx_methodology} summarizes the workflow and its alignment with the RQs.

\subsubsection{\textbf{Step 1: Dataset and Model Selection}}
We selected three production-grade RAG frameworks, LangChain~\cite{hchase22langchain}, Quivr~\cite{girard23quiver}, and RAGFlow~\cite{infinitflow24ragflow}, to capture architectural diversity. The corrected RQ1 comparison runs on the LangChain pipeline over 300 paired QA instances; the SE transfer study archives pipeline-level outputs for all three. Each pipeline follows a standard architecture of ingestion, semantic indexing, retrieval, and generation~\cite{lewis2020retrieval}, with the same embedding and language models within each experiment, so that observed differences reflect system behavior rather than configuration. Documents are chunked, embedded, and stored in vector databases for similarity-based retrieval~\cite{malkov2018hnsw}.

We used a cross-domain corpus of 9.7M documents (web-crawled search results, Wikipedia-style entries, specialized technical documentation) to extract a balanced general-domain stress benchmark of 300 QA pairs, stratified across five scenarios of 60 pairs each: numeric retrieval (S1), date-time reasoning (S2), multiple-choice disambiguation (S3), multi-part fact extraction (S4), and unanswerable queries (S5). This benchmark isolates evaluator behavior under controlled failure modes; a separate SE benchmark tests applicability on repository artifacts. For recommendation testing, a disjoint document pool supplies 150 unseen baseline failures (30 reserved for an expert arm that is future work, 120 used in the three-policy comparison). For SE transfer, repository documents are partitioned into disjoint development and test halves \emph{before} new QA pairs are generated.

\subsubsection{\textbf{Step 2: Benchmark Construction}}
The benchmark draws on factual~\cite{kwiatkowski2019natural}, multi-hop~\cite{yang2018hotpotqa}, unanswerable, and multiple-choice question types, each stressing a different component of the pipeline; Table~\ref{tab:scenarios} defines each scenario and its SE relevance. A QA generation pipeline produces question--answer pairs grounded in the indexed corpus. For answerable scenarios, questions are generated from source chunks and paired with a reference answer from the same context, preserving traceability between query and evidence. For unanswerable scenarios, the pipeline selects questions whose information is absent from the context and uses an explicit abstention reference. Multiple-choice items include one correct option and distractors. A stratified subset of 56 items was manually reviewed to form the ground-truth calibration set for the automated judge; its size follows Cochran's formula with finite-population correction (\S\ref{sec:rqs_stats}).

\begin{table*}[!ht]
\centering
\caption{Benchmark evaluation scenarios ($n=60$ QA pairs each, $N=300$ total). Each scenario targets a distinct RAG failure mode; the SE Relevance column indicates where the failure is most consequential.}
\label{tab:scenarios}
\begin{tabular}{@{}c l p{8cm} p{4cm}@{}}
\toprule
\textbf{ID} & \textbf{Name} & \textbf{Description}
  & \textbf{SE Relevance} \\
\midrule
\textbf{S1} & Numeric & Exact numerical answers (versions, counts, years) & Dependency version checks \\
\textbf{S2} & DateTime & Temporal and chronological reasoning & Release timelines, changelogs \\
\textbf{S3} & Multi-Choice & Option selection with distractors; tests structured output & API disambiguation \\
\textbf{S4} & Multipart & Multi-part questions requiring cross-sentence synthesis & Bug triage, onboarding docs \\
\textbf{S5} & Unanswerable & No correct answer derivable from context; tests calibrated abstention & Safety-critical refusal \\
\bottomrule
\end{tabular}
\end{table*}

\subsubsection{\textbf{Step 3: Framework Instantiation}}
RAGLynx has three components: a QA generation module, an evaluation and diagnostic module, and a recommendation engine. The RQ1 experiment evaluates the semantic rubric alone (precision, recall/F1, and coverage dimensions; correctness, completeness, and contextual relevance), in which justified abstention counts as correct. The RQ2 experiments add lexical BLEU/ROUGE signals and examine semantic--lexical divergence as a diagnostic signal. The two channels are kept separate rather than treated as interchangeable correctness measures. The recommendation engine maps diagnosed failure categories to one of three interventions: semantic chunking, top-$k$ retrieval expansion, or refusal-aware prompting. For the held-out recommendation experiment, failure categories are assigned by an LLM-based router (gpt-oss-120b), rather than predefined numerical thresholds. For each failed instance, the router receives the scenario, question, reference answer, baseline response, retrieved context, RAGLynx scores and explanations, and BLEU/ROUGE overlap scores. It assigns one of six categories: retrieval gap, unsupported answer, incomplete evidence, format error, abstention error, or other. The router also recommends one of three interventions: semantic chunking, top-k expansion, or refusal-aware prompting. Intervention outcomes are not provided to the router when making its recommendation.

\subsubsection{\textbf{Step 4: Empirical Evaluation}}
\emph{Evaluator reliability.} All evaluators are applied to the same 300 QA instances. \emph{Evaluator correctness} is the rate at which an evaluator's PASS/FAIL verdict matches the verdict of a neutral LLM judge calibrated against human annotations; it measures the evaluator, not the underlying RAG system. No fixed numerical PASS/FAIL thresholds are applied to RAGAS or RAGChecker. Instead, a neutral LLM judge (gpt-oss-120b) first determines whether the generated response is correct using the question, reference answer, and response. It then examines the evaluator's raw metrics, including RAGAS faithfulness and answer relevancy and RAGChecker's claim-level scores, to determine whether the evaluation accurately reflects the response's correctness. The evaluator receives PASS when its assessment is consistent with the judge's correctness decision and FAIL otherwise. The judge prompt explicitly prohibits numerical cutoffs. An initial RAGAS run with \texttt{gpt-oss-120b}~\cite{gptoss2025} produced parse/NaN failures that vanished under the official \texttt{gpt-4o}-based setup; we report only the corrected run and treat the earlier failures as a model-interface robustness observation, not evidence for the correctness gap.
\emph{Diagnosis and optimization.} RAGLynx is then applied to diagnose bottlenecks with semantic and lexical signals, and the three interventions are introduced into the pipelines, with answer quality and latency measured. A stratified sample of automated evaluations is compared against human judgments as a calibration step.

\subsubsection{\textbf{Step 5: Research Question Analysis}}
RQ1 evaluates evaluator reliability; RQ2 the diagnostic meaning of semantic--lexical signals and whether targeted or diagnosis-guided interventions improve utility; RQ3 SE applicability on a benchmark built from code commits, issue discussions, and documentation of mature repositories, generated with the same scenario-driven methodology plus grounding and disambiguation rules.

\subsection{Research Questions and Statistical Analysis}
\label{sec:rqs_stats}
We primarily use non-parametric tests with Holm--Bonferroni correction~\cite{holm1979simple}, report effect sizes alongside significance tests, and use $\alpha=0.05$.

\noindent{\rqone}\label{sec:rq1}\\
We compare the RAGLynx semantic evaluator, RAGAS, and RAGChecker on $N=300$ shared instances from the corrected LangChain run. \textbf{Statistical analysis.} \emph{McNemar's test}~\cite{agresti2002categorical} compares paired PASS/FAIL outcomes. Judge--human agreement is measured with \emph{Cohen's $\kappa$}~\cite{cohen1960kappa}, with $\kappa\ge0.80$ read as ``almost perfect'' on the Landis--Koch scale~\cite{landis1977kappa}. The human sample size follows \emph{Cochran's formula}~\cite{cochran1977} with finite-population correction (90\% confidence, $\pm10\%$ margin, $N=300$, giving 56 items), using proportional stratified sampling across difficulty levels.

\noindent{\rqtwo}\label{sec:rq2}\\
\textbf{(a) Ablation.} Semantic-only, lexical-only, and hybrid configurations are compared on 300 QA pairs. \textbf{(b) Divergence validation.} We examine 84 semantic-high/lexical-low cases (semantic $\ge0.8$, lexical $<0.1$) alongside 84 matched controls under blind human annotation, distinguishing genuine errors from correct responses with different wording. \textbf{(c) Blind utility study.} Three single-variable interventions are applied over a baseline: (A) semantic chunking, (B) top-$k$ expansion ($k{=}8$), and (C) refusal-aware prompting. An independent blind judge (\texttt{gpt-oss-120b}) sees only the question, gold answer, and generated response, and rates Correctness, Usefulness, and Trustworthiness (1--5 Likert), yielding 1,200 ratings. \textbf{(d) Held-out recommendation.} On 120 baseline failures from a disjoint corpus we compare three policies: (A) per-case RAGLynx-guided selection, (B) random selection, and (C) one fixed intervention, semantic chunking. Each intervention is also applied within each predicted failure category. The expert-policy arm is reserved for future work.
\textbf{Statistical analysis.} The \emph{Friedman test}~\cite{conover1999practical} compares the three configurations, with Holm-corrected \emph{Wilcoxon signed-rank} post-hoc tests~\cite{demsar2006statistical}; Kendall's $W$ and $r$ quantify magnitude. For the utility study we apply $\chi^2$ tests to binarized ratings (Likert $\ge4$) to handle ceiling effects~\cite{cliff1993dominance} and paired Wilcoxon tests with Holm correction to per-question differences. Policies are compared on the same 120 failures with paired Wilcoxon tests and bootstrap confidence intervals; conclusions about the router rest on between-policy comparisons, not within-arm before/after gains.

\noindent{\rqthree}\label{sec:rq3}\\
The 1,100 SE repository documents (50 repositories) are split within repository into 550 development and 550 held-out test documents. Four rule configurations (Run~1 baseline, Run~2 grounding rules, Run~3 disambiguation rules, Run~4 validated with a four-layer check) are replayed on 150 development QA pairs. Run~4 is then \emph{frozen} and compared with Run~1 on 150 QA pairs generated from the untouched test documents, and evaluated on 60 QA pairs from 10 additional repositories. Two annotators rate 60 test responses per run as correct, partially correct, or incorrect. Because the rules were originally developed on an earlier SE benchmark, this protocol tests transfer of finalized rules to unseen documents, not wholly prospective rule invention. \textbf{Statistical analysis.} The \emph{Wilcoxon signed-rank test} evaluates paired improvements across runs~\cite{demsar2006statistical} (effect size $r=Z/\sqrt{N}$); the \emph{Mann--Whitney U test} compares unpaired general-domain and SE results~\cite{conover1999practical} (rank-biserial $r_{rb}=1-2U/(n_1n_2)$). Human agreement with the independent correctness judge is reported separately from agreement with RAGLynx PASS/FAIL, since the latter judges the evaluation decision, not the answer.

\subsection{Reasoning Capability as an Operational Proxy}
\label{sec:reasoning-method}
Internal model traces are inaccessible in black-box deployments, so we operationalize reasoning capability indirectly: each scenario stresses a distinct dimension (S2 temporal, S4 cross-document synthesis and multi-step inference, S5 uncertainty handling), and scenario-level pass rates serve as a proxy. This is an operational definition, not a measurement of internal reasoning. The corrected RQ1 run uses \texttt{gpt-4o} for RAGLynx/RAGAS evaluator calls and \texttt{gpt-oss-120b} for neutral judging; the SE experiments use \texttt{gpt-oss-120b} and BGE-M3~\cite{bgem3}. This separation reduces, but does not eliminate, LLM-as-judge dependence. Our replication package is available online~\cite{anonymous2026raglynx}.

\section{Results}
\label{sec:results}
Statistical significance is assessed at $\alpha=0.05$ throughout.

\subsection{RQ1: Evaluator Reliability}
\label{sec:result_rq1}
This experiment evaluates the scenario-aware semantic rubric of RAGLynx on $N=300$ paired evaluations; the lexical/hybrid layer is evaluated separately in RQ2.

\begin{figure}[t]
  \centering
  \includegraphics[scale=0.3]{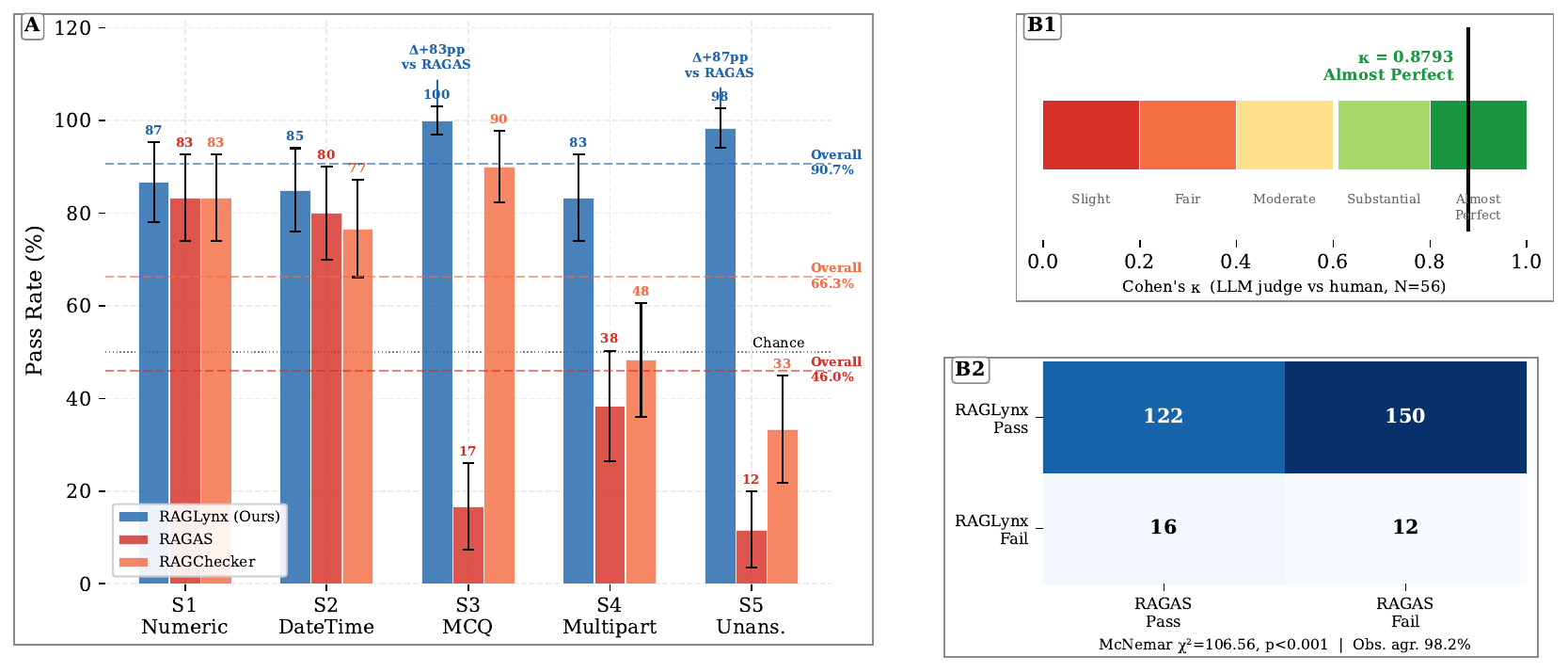}
  \caption{RQ1: Evaluator reliability.
  \textbf{(A)} Scenario-level pass rates with 95\% Wilson CI ($n=60$/scenario); dashed lines mark overall averages. RAGLynx achieves 100\% on S3~MCQ and 98.3\% on S5~Unanswerable, while RAGAS reaches 16.7\% and 11.7\%.
  \textbf{(B)} Top: Cohen's $\kappa=0.8793$ for LLM judge vs.\ human annotators ($N=56$). Bottom: McNemar contingency matrix for RAGLynx vs.\ RAGAS ($\chi^2=106.56$, $p<0.001$).}
  \label{fig:rq1}
\end{figure}

\textbf{Overall reliability.}
The RAGLynx semantic evaluator achieves a \textbf{90.7\%} evaluator correctness versus \textbf{46.0\%} for RAGAS and \textbf{66.3\%} for RAGChecker (+44.7~pp and +24.4~pp). McNemar's test confirms both differences ($\chi^2=106.56$ and $\chi^2=45.88$, both $p<0.001$).
The contingency matrix (Fig.~\ref{fig:rq1}B) shows a strong asymmetry: RAGLynx passes 150 instances that RAGAS fails, versus 16 in the opposite direction (9.4:1); both evaluators pass 122 instances, and both fail 12.

\textbf{Judge validity.}
The LLM judge achieves $\kappa=0.8793$ (almost perfect) against 56 human-reviewed annotations at 98.2\% observed agreement (Fig.~\ref{fig:rq1}B, top). %
This human-calibrated signal has residual judge dependence and a small calibration sample (\S\ref{sec:threats}).

\textbf{Scenario-level analysis.}
Table~\ref{tab:scenarios_3way} and Fig.~\ref{fig:rq1}A show that gains are not uniform. On factoid scenarios (S1, S2) the three evaluators perform comparably (RAGLynx leads by 3.3--5.0~pp). The divergence occurs on S3--S5. On S3, RAGAS reaches 16.7\% versus 100\%: it awards partial credit by token overlap irrespective of whether the correct option is identified. On S5, RAGAS (11.7\%) and RAGChecker (33.3\%) fall well below RAGLynx (98.3\%) because both penalize appropriate abstention, which yields no overlap or claims to credit. On S4, RAGLynx leads by 45.0~pp. S3, S4, and S5 together account for at least 129 of the 150 one-directional disagreements (50, 27, and 52 instances, from per-scenario pass-count differences). These failures follow from design objectives (RAGAS rewards grounded content; RAGChecker verifies claims), not from implementation bugs.

\begin{table}[t]
\centering
\caption{Scenario-level pass rates for the corrected RQ1 run. $\Delta$ = RAGLynx $-$ RAGAS.}
\label{tab:scenarios_3way}
\resizebox{\columnwidth}{!}{%
\begin{tabular}{@{}lccrr@{}}
\toprule
\textbf{Scenario} & \textbf{RAGLynx} & \textbf{RAGChecker} & \textbf{RAGAS} & \textbf{$\Delta$} \\
\midrule
S1 Numeric        & 86.7\% & 83.3\% & 83.3\% & +3.3~pp \\
S2 DateTime       & 85.0\% & 76.7\% & 80.0\% & +5.0~pp \\
S3 Multi-choice   & \textbf{100.0\%} & 90.0\% & 16.7\% & \textbf{+83.3~pp} \\
S4 Multipart      & 83.3\% & 48.3\% & 38.3\% & +45.0~pp \\
S5 Unanswerable   & \textbf{98.3\%} & 33.3\% & 11.7\% & \textbf{+86.7~pp} \\
\midrule
\textbf{Overall}  & \textbf{90.7\%} & 66.3\% & 46.0\% & \textbf{+44.7~pp} \\
\bottomrule
\end{tabular}}
\end{table}

\begin{rqanswerbox}
\textbf{Finding RQ1.}
\textit{The RAGLynx semantic evaluator achieves 90.7\% evaluator correctness, 44.7~pp above RAGAS and 24.4~pp above RAGChecker, with the largest gains on failure-prone scenarios (S3: +83.3~pp, S4: +45.0~pp, S5: +86.7~pp), under a judge validated at $\kappa=0.8793$ against human annotators.}
\end{rqanswerbox}

\subsection{RQ2: Diagnostics, Interventions, and Recommendation}\label{sec:result_rq2}
We first examine what semantic--lexical disagreement reveals, then report paired intervention effects by scenario, and finally test diagnosis-guided selection on unseen failures.

\begin{figure}[t]
  \centering
  \includegraphics[scale=0.3]{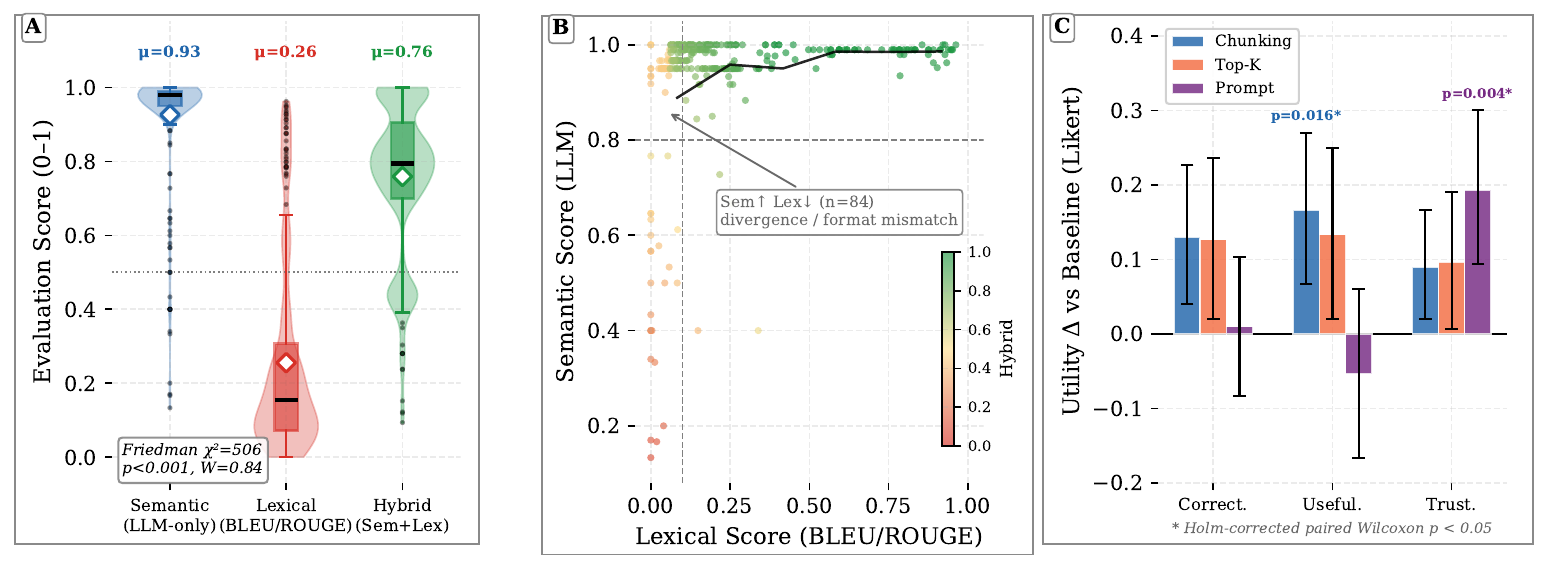}
  \caption{RQ2 ($N=300$).
  \textbf{(A)} Score distributions: semantic is ceiling-concentrated ($\mu=0.93$), lexical is conservative ($\mu=0.26$), hybrid $\mu=0.76$; Friedman $\chi^2=506$, $W=0.84$, $p<0.001$.
  \textbf{(B)} Semantic vs.\ lexical score, coloured by hybrid score; the 84 Sem$\uparrow$\,Lex$\downarrow$ instances are divergence/format-mismatch cases, not confirmed hallucinations (the lexical channel is strongly influenced by answer/reference length).
  \textbf{(C)} Utility $\Delta$ vs.\ baseline per intervention and dimension (95\% CI); read alongside the Holm-corrected paired tests.}
  \label{fig:rq2}
\end{figure}

\textbf{Score distributions.}
Semantic-only scores are ceiling-concentrated ($\mu=0.93$; 64\% of scores $\ge0.95$): strong enough to support the RQ1 comparison but too coarse for diagnosis. Lexical-only scores are considerably lower
($\mu=0.26$; 82\% below 0.50), with substantial sensitivity
to response length relative to the reference answer,
particularly when longer correct responses are compared
with terse references. The three configurations differ significantly (Friedman $\chi^2=506.35$, $W=0.84$, $p<0.001$; all Holm-corrected Wilcoxon pairs $p<0.001$). This shows that the metrics capture different aspects of answers; it does not establish that adding lexical scores improves error detection, and because the hybrid is a function of the other two, a significant difference is expected.

\textbf{What divergence reveals.}
Fig.~\ref{fig:rq2}B plots instances by semantic and lexical score; 84 (28\%) fall in the Sem$\uparrow$\,Lex$\downarrow$ region. We initially hypothesized that these are hallucination candidates, but blind validation does not support this. The cases concentrate in S5 Unanswerable (50), S1 Numeric (22), and S2 DateTime (12); lexical score correlates with the log response/reference length ratio ($r=-0.62$); 78 of 84 divergent responses receive blind-judge Correctness $\ge4$; and against judge-defined incorrect answers divergence attains AUC $=0.35$, versus 0.93 for the semantic score alone.
Blind human validation of 168 divergence and control
cases further contradicted the hallucination-detection
hypothesis. After excluding six cases with reference-answer
problems, 162 valid responses remained. None of the 82 valid
flagged responses was classified as hallucinated, while one
hallucination was identified among the 80 controls, yielding
a flag precision and recall of 0.00. The very low prevalence
of hallucinations limits broader conclusions about recall. We therefore interpret divergence as a signal of \emph{answer-format mismatch}, for example a verbose refusal against a terse abstention reference, useful as a cue for reference normalization or format-aware prompting. We make no claim of hallucination detection.

\textbf{Intervention utility.}
Table~\ref{tab:utility} reports the 1,200-rating blind utility study. Semantic chunking (A) gives the largest overall gain (+0.129), improving Correctness (+0.130) and Usefulness (+0.166), and improves S4 Multipart Correctness by +0.60. Top-k expansion (B) yields comparable Correctness improvements (+0.127) but incurs approximately 12.0\% additional latency relative to baseline, compared with 6.0\% for semantic chunking. Refusal-aware prompting (C) uniquely improves Trustworthiness (+0.193; $\chi^2=6.18$, $p=0.013$, the only significant binarized $\chi^2$ result; Fig.~\ref{fig:rq2}C) at a Usefulness cost ($-0.054$), consistent with calibrated abstention~\cite{wen2025knowyourlimits,madhusudhan2025abstention}. All other $\chi^2$ tests have $p\ge0.10$. Under paired Wilcoxon tests with Holm correction, chunking on Usefulness ($p=0.016$) and prompting on Trustworthiness ($p=0.004$) are significant. Effects are therefore scenario-specific rather than uniform. \textbf{Human validation of utility ratings.}
We assessed the utility judge using a stratified sample of 80 responses, selecting four from each of the 20 intervention-by-scenario combinations (four configurations and five scenarios). Two human evaluators reviewed disjoint subsets of 40 responses each. They examined the question, reference answer, generated response, and the LLM judge's scores and reasoning, then indicated agreement or disagreement for Correctness, Usefulness, and Trustworthiness. Agreement was observed in 229 of 240 dimension-level judgments (95.4\%). Because the evaluators reviewed different responses and could see the judge's assessments, this measures human agreement with the automated judge rather than independent inter-rater reliability.

\begin{table}[t]
\centering
\caption{Blind utility study ($N{=}300$ questions $\times$ 4 configurations $=$ 1,200 evaluated responses; mean Likert ratings, 1--5). $\Delta$: change vs.\ baseline. $^{*}$: $p_{\mathrm{adj}}<0.05$ (paired Wilcoxon, Holm correction over nine comparisons).}
\label{tab:utility}
\begin{tabular}{@{}lrrrr@{}}
\toprule
\textbf{Group} & \textbf{Correct.} & \textbf{Useful.} & \textbf{Trust.} & \textbf{Overall} \\
\midrule
Baseline             & 4.410 & 4.207 & 4.547 & 4.388 \\
A -- Chunking        & 4.540 & 4.373$^*$ & 4.637 & 4.517 \\
B -- Top-K ($k=8$)   & 4.537 & 4.340 & 4.643 & 4.506 \\
C -- Prompt Eng.     & 4.420 & 4.153 & 4.740$^*$ & 4.438 \\
\midrule
$\Delta$ A & +0.130 & +0.166$^*$ & +0.090 & \textbf{+0.129} \\
$\Delta$ B & +0.127 & +0.133 & +0.096 & +0.118 \\
$\Delta$ C & +0.010 & $-$0.054 & \textbf{+0.193}$^*$ & +0.050 \\
\bottomrule
\end{tabular}
\end{table}

\textbf{Diagnosis-guided recommendation on unseen failures.}
On 120 held-out baseline failures (Table~\ref{tab:policy}), per-case RAGLynx-guided allocation (A) improves mean utility by +0.961, against +0.697 for random allocation (B) and +0.314 for fixed semantic chunking (C). A outperforms C (paired Wilcoxon $p<0.001$; +0.65) but not B (+0.26, $p=0.149$). Correctness reaches $\ge4$ for 45/120 cases under A, 31/120 under B, and 19/120 under C. These results support an advantage over a fixed practice, not a statistically established advantage over random choice.

\begin{table}[t]
\centering
\caption{Held-out policy comparison on 120 unseen failures, and best intervention
per predicted failure category (mean utility gain).}
\label{tab:policy}
\small
\setlength{\tabcolsep}{5pt}
\begin{tabular}{@{}l@{\hspace{8pt}}l@{\hspace{6pt}}c@{\hspace{6pt}}c@{}}
\toprule
\textbf{Policy} & \textbf{Selection rule} & \textbf{Gain} & \textbf{$\ge$4} \\
\midrule
A & RAGLynx-guided & +0.961 & 45/120 \\
B & Random & +0.697 & 31/120 \\
C & Fixed (chunking) & +0.314 & 19/120 \\
\midrule
\multicolumn{4}{@{}l}{\textit{Best intervention by diagnosis}} \\
\midrule
Retrieval gap (43) & Top-$k$ expansion & +1.07 & \\
Unsupported (41) & Refusal-aware prompt & +1.04 & \\
Incomplete (16) & Semantic chunking & +0.54 & \\
Other (17) & Refusal-aware prompt & +1.35 & \\
Format (3) & too few cases & -- & \\
\bottomrule
\end{tabular}
\end{table}

\textbf{Per-diagnosis effects.} The best intervention varies by failure type (Table~\ref{tab:policy}, lower block). This breakdown is descriptive; the per-case router is experimental, not a validated released component.
\begin{rqanswerbox}
\textbf{Finding RQ2.}
\textit{Semantic--lexical divergence is primarily a response-format diagnostic, not a reliable hallucination detector. Interventions yield scenario-specific utility gains (chunking +0.129 overall; prompting +0.193 on Trustworthiness), and diagnosis-guided selection beats the best fixed intervention on unseen failures ($p<0.001$) but not random allocation ($p=0.149$).}
\end{rqanswerbox}

\subsection{RQ3: SE Domain Applicability}
\label{sec:result_rq3}
RAGLynx is applied to RAG pipelines built from 50 mature open-source repositories, with QA pairs derived from GitHub issue discussions, commit messages, and technical documentation. In the SE experiments, RAGLynx pass rate measures agreement between the evaluator's verdict and the adjudicated evaluation verdict. This differs from answer correctness, which measures whether the generated response is factually correct.

\begin{figure}[t]
  \centering
  \includegraphics[scale=0.29]{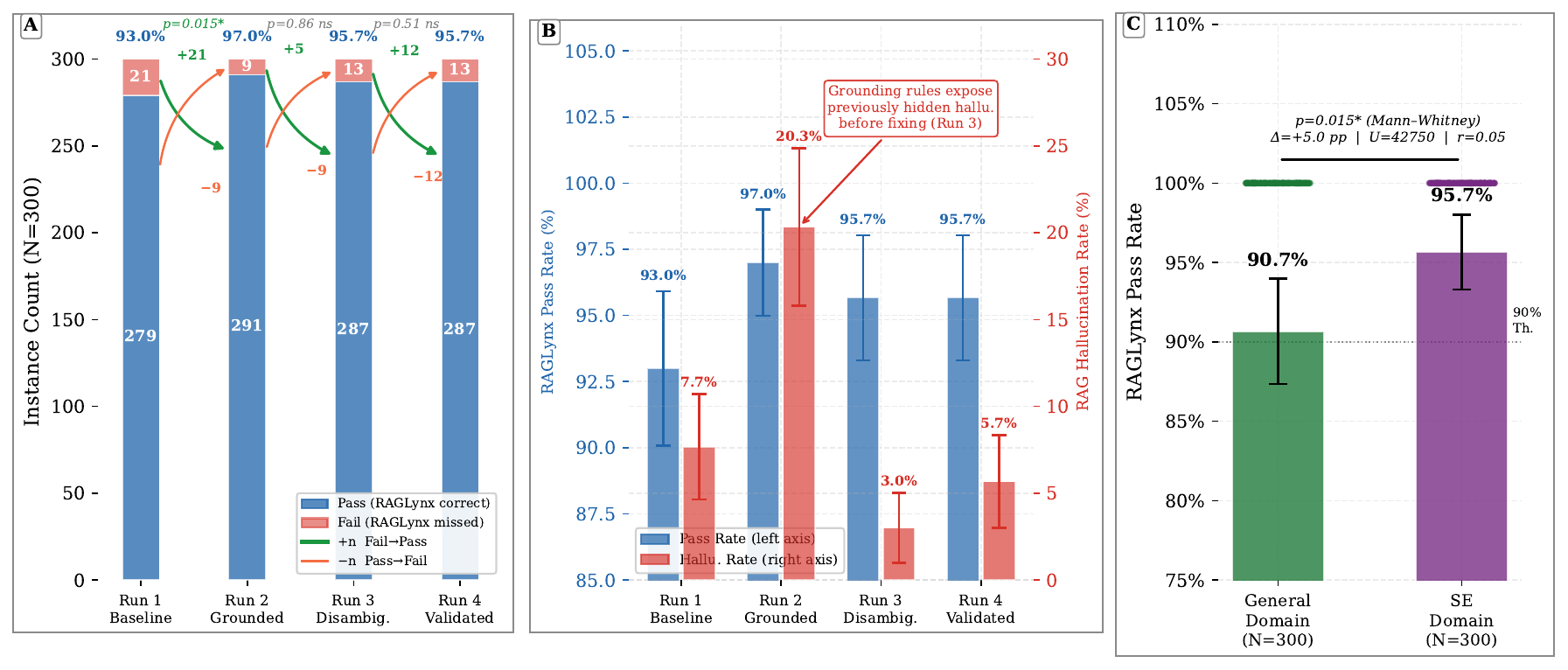}
 \caption{RQ3, development runs. \textbf{(A)} Instance-level transitions across four runs (green: Fail$\to$Pass; orange: Pass$\to$Fail) with Wilcoxon significance. \textbf{(B)} Pass rate (blue, left) and hallucination rate (red, right); the Run~2 spike reflects hallucinations exposed before disambiguation. \textbf{(C)} Domain comparison with 95\% Wilson CIs (Mann--Whitney $U{=}42750$, $p{=}0.015$, $r{=}0.05$); this test does not apply to the held-out results (Table~\ref{tab:se}).}
  \label{fig:rq3}
\end{figure}

\begin{table}[t]
\centering
\caption{SE results by evaluation regime (\%; utility on 1--5).
``Dev'' = data used during rule tuning (optimistic reference).
Held-out and new-repo rows evaluate the \emph{frozen} Run~4 system.}
\label{tab:se}
\small
\setlength{\tabcolsep}{9pt}
\begin{tabular}{@{}l@{\hspace{8pt}}l@{\hspace{8pt}}c@{\hspace{7pt}}c@{\hspace{7pt}}c@{\hspace{7pt}}c@{}}
\toprule
\textbf{Split} & \textbf{System} & \textbf{Pass} & \textbf{Corr.} & \textbf{Hall.} & \textbf{Util.} \\
\midrule
Dev ($n$=150) & Run 4 & 98.7 & 73.3 & 8.0 & 3.99 \\
Held-out ($n$=150) & Run 1 & 92.0 & 53.3 & 12.7 & 3.53 \\
Held-out ($n$=150) & Run 4 & 95.3 & 72.0 & 5.3 & 3.94 \\
New repos ($n$=60) & Run 4 & 98.3 & 65.0 & 10.0 & 3.63 \\
\bottomrule
\end{tabular}
\end{table}

\textbf{Optimization trajectory (development).}
The pass rate improves from Run~1 to Run~2 (93.0\%$\to$97.0\%; Wilcoxon $p=0.015$, $r=0.13$) while the confident-hallucination rate temporarily rises from 7.67\% to 20.33\%. This is not necessarily a regression in answer quality: grounding rules expose hallucinations that were previously hedged or refused. Run~3 disambiguation rules reduce the rate to 3.00\%, and Runs~3--4 stabilize at a 95.7\% pass rate (Wilcoxon $p=0.865$ and $0.507$; the final hallucination rate is 5.67\%). Instance-level transitions (Fig.~\ref{fig:rq3}A) show 21 newly passing instances against 9 regressions for Run~1$\to$2, and 12 improvements against 12 regressions for Runs~3--4, consistent with convergence. The SE pass rate (95.7\%) is higher than the general-benchmark rate (90.7\%), significantly but with a negligible effect (Mann--Whitney $U=42750$, $p=0.015$, $r=0.05$). Because the benchmarks contain different items, we read this only as ``no degradation'' under this protocol, not as evidence that SE is easier or that transfer is established. These runs were iteratively tuned on this benchmark and are development evidence.\\
\textbf{Held-out generalization.}
Table~\ref{tab:se} separates development, held-out, and cross-repository results. On unseen documents, the frozen Run~4 raises answer correctness from 53.3\% to 72.0\% (+18.7~pp) and reduces confident hallucinations from 12.7\% to 5.3\% (7.4 points); the evaluator pass rate moves from 92.0\% to 95.3\%. Two annotators rated 60 held-out responses per run. On Run~4, each reached $\kappa=0.81$ with the independent answer-correctness judge, but only $\kappa\approx0.07$--$0.09$ with RAGLynx's own PASS/FAIL verdict. The constructs differ: PASS/FAIL judges the \emph{evaluation decision}, whereas correctness judges the \emph{answer}, so agreement with one must not be read as agreement with the other. On 10 unseen repositories (60 QA pairs), the frozen system reaches a 98.3\% pass rate but only 65.0\% correctness and 10.0\% confident hallucinations, with weaker date-time performance. Transfer is therefore partial.

\begin{rqanswerbox}
\textbf{Finding RQ3.}
\textit{Rules frozen after development improve answer correctness (53.3\%$\to$72.0\%) and reduce confident hallucinations (12.7\%$\to$5.3\%) on unseen documents. Transfer to unfamiliar repositories is partial (65.0\% correctness), especially for date-time questions. The original 95.7\% development pass rate should not be read as a generalization estimate.}
\end{rqanswerbox}

\section{Discussion}
\label{sec:discussion}
We organize the discussion around four findings that change how RAG evaluation and optimization should be practiced. For each we state the evidence (with 95\% Wilson intervals computed from the reported counts), the alternative explanations we cannot rule out, and what would settle them. Throughout, \emph{evaluator pass rate} denotes the agreement of an evaluator's verdict with the adjudicated verdict; it measures the evaluator, not the RAG system under test.

\textbf{Finding 1: Evaluator validity is scenario-dependent, and factoid-only validation hides it.}
\emph{Evidence.} Evaluator correctness is 90.7\% (95\% CI 86.8--93.5) for RAGLynx, 66.3\% (60.8--71.4) for RAGChecker, and 46.0\% (40.4--51.7) for RAGAS; the intervals do not overlap, and the paired discordant counts (150 vs.\ 16) are lopsided. Yet on S1--S2 the three evaluators lie within 5~pp of each other, so a meta-evaluation restricted to factoid questions would have judged them interchangeable. The gaps open on S3--S5, where an evaluator must credit a discrete choice, a refusal, or a complete multi-part answer. RAGAS' overlap- and embedding-based scoring has no obvious way to credit a refusal or an option choice, and RAGChecker's claim-level verification has nothing to verify when a system abstains, a plausible explanation of its 33.3\% on S5 that we did not confirm by inspecting its internals. The 45~pp gap on S4, where abstention plays no role, shows that the baselines' weaknesses are not limited to refusals.
\emph{Alternative explanations.} (i)~\emph{Design envelope:} the baselines were not designed for abstention or option selection, so S3/S5 measure them outside their intended use, while the RAGLynx rubric was designed for these scenarios. A fairer test would add a simple abstention rule to the baselines. (ii)~\emph{Correlated judging:} RAGLynx and the neutral judge are both LLM rubric readings of the same answer, so shared biases could inflate their agreement relative to overlap-based scores. The judge agrees with humans on 55 of 56 items (98.2\%; 95\% CI 90.6--99.7), so judge error of up to about 9\% cannot by itself produce a 24--45~pp gap unless errors systematically align with RAGLynx's verdicts, which a different-family judge or full human labeling of S3 and S5 would test. (iii)~\emph{Synthetic unanswerables:} S5 questions were selected because the answer is absent from the context; near-miss cases with partially related evidence are harder, so 98.3\% is probably an upper bound.
\emph{Consequence (by inference, not experiment).} An optimizer that maximizes a score passing only 11.7\% of correct abstentions is pushed to answer when it should refuse, trading calibrated refusal for confident errors, the behavior SE assistants can least afford. The portable contribution is therefore the protocol of validating an evaluator per scenario, not a claim that one evaluator is universally better. Technical execution failures (our initial \texttt{gpt-oss-120b}/RAGAS parse errors) should also be reported separately from substantive correctness failures.

\textbf{Finding 2: Semantic--lexical divergence is a format signal, and the negative result is informative.}
\emph{Evidence.} Divergent cases concentrate in S5 (50 of 84, 60\%) and track the log response/reference length ratio ($r=-0.62$): the dominant pattern is a verbose, correct refusal scored against a terse abstention reference. Of the 84 cases, 78 (92.9\%; 85.3--96.7) received blind-judge Correctness $\ge4$, and divergence discriminates judge-defined errors worse than chance (AUC $=0.35$ vs.\ 0.93 for the semantic score). Hybrid scores that combine the channels inherit the length bias, and the significant Friedman result only shows that the channels differ, as expected for a hybrid that is a function of both.
\emph{Alternative explanations.} An AUC below 0.5 should not be read as an ``inverse detector'': the semantic score is ceiling-concentrated (64\% of scores $\ge0.95$), judge-defined errors are few, and the AUC estimate is correspondingly imprecise, so its interval should be reported with the number of errors behind it. More fundamentally, our lexical channel measures overlap with the \emph{reference answer}, not support from the \emph{retrieved context}. A hallucination signal should compare the answer with the evidence, so our negative result concerns reference overlap, not lexical grounding in general; overlap with retrieved passages after length normalization is a natural next test. The prompting trade-off agrees with the format account: refusal-aware prompting raises Trustworthiness ($+0.193$) but lowers Usefulness ($-0.054$), consistent with calibrated but wordier refusals. Divergence is thus a cue for reference normalization or format-aware prompting; it is not an error alarm.

\textbf{Developer feedback.}
21 developers (11 open-source contributors, six industry practitioners, four graduate students) ran RAGLynx on their own pipelines. We advertised the study in a public developer community channel and sent invitations by email to 150 developers between May and July 2026; 21 completed the study (response rate 14\%). Eligibility required prior experience building or maintaining a RAG pipeline (at least one production or research deployment). Email addresses were obtained from publicly listed maintainer contacts on open-source RAG-related repositories and from professional networks; no private or purchased lists were used. The study was approved under the institutional ethics review board; participants gave informed consent and no personal data were retained. The tool displayed a map of responses with high semantic score and low lexical overlap, explained neutrally as such, without the word ``hallucination''. Participants rated the map useful (4.4/5) and trustworthy (4.5/5), and 14 of 21 (67\%) answered ``Yes'' to whether it helped them notice cases deserving a closer look (e.g., format mismatches, length differences, or answers needing verification). All 21 also checked flagged responses against the retrieved passage or source document: of 168 reviewed cases (median 7 per participant, range 4--12; distinct from the 168 items in our blind annotation), 41 (24\%) were judged clearly incorrect, 97 (58\%) correct but worded or formatted differently, and 30 (18\%) unclear. This agrees with our blind analysis: the map directs attention to responses worth verifying, but most flagged responses are fine, so it is not a reliable hallucination detector. Developers found a higher share of errors (24\%) than the blind judge (6 of 84, 7\%), which may reflect their different pipelines and annotators. The sample is small and self-selected, since respondents who agreed to run RAGLynx on their own pipelines are likely more interested in RAG evaluation than non-respondents, which may inflate perceived usefulness; the questionnaire is unvalidated; participants did not review unflagged responses, so we cannot compare error rates inside and outside the flagged region. We therefore treat these results as exploratory evidence of perceived usefulness.

\textbf{Finding 3: No single intervention dominates, and diagnosis-guided selection is not yet shown to beat chance.}
\emph{Evidence and magnitude.} Chunking's overall gain ($+0.129$) closes about 21\% of the available headroom (baseline overall 4.388 of 5), is concentrated on multi-part questions ($+0.60$ on S4), and is significant only for Usefulness under paired tests ($p=0.016$). Because baseline ratings are near the ceiling, we binarized ratings (Likert $\ge4$), which discards magnitude. The much larger gains in the recommendation study (up to $+0.96$) arise on \emph{baseline failures}, where headroom is large, so effect sizes cannot be compared across the two studies. On the same 120 failures, guided selection beats fixed chunking by $+0.65$ ($p<0.001$), but its $+0.26$ edge over random allocation ($p=0.149$) is statistically indistinguishable from zero; Correctness $\ge4$ is reached in 37.5\% (29.4--46.4) vs.\ 25.8\% (18.8--34.3) of cases, a difference of 11.7~pp whose approximate interval just touches zero.
\emph{Alternative explanations.} The null against random has three readings we cannot separate: noisy diagnostic categories; a random policy that picks the best of three interventions a third of the time; and a sample ($n=120$) too small for an effect of this size. Moreover, failures were selected \emph{because} the baseline failed, so almost any change improves them through regression toward the mean; only between-policy contrasts on identical failures are interpretable, never within-arm before/after gains. The per-category winners (retrieval gap: top-$k$ $+1.07$; unsupported answer: prompting $+1.04$; incomplete evidence: chunking $+0.54$) are maxima over three noisy estimates in cells of 43, 41, and 16 cases, and are therefore biased upward (winner's curse); they are hypotheses to confirm on fresh failures, not effect estimates. For chunking, paragraph-level boundaries plausibly preserve the coherence of retrieved evidence better than fixed-length chunks, but our design varies chunk size, chunk count, and boundary placement together at fixed $k$, so the mechanism is confounded. Our utility judge sees only the question, gold answer, and response, with no access to RAGLynx scores or intervention labels, which mitigates but does not remove circularity.
\emph{What would settle it.} A larger recommendation trial sized from the observed variance, with diagnostic categories fixed in advance and the expert-rule arm included.

\textbf{Finding 4: Evaluator reliability is not system quality, and development gains overstate transfer.}
\emph{Evidence.} Across the development set, held-out documents, and new repositories, evaluator pass rate stayed high (98.7\%, 95.3\%, 98.3\%) while answer correctness was 73.3\%, 72.0\%, and 65.0\%, and confident hallucinations were 8.0\%, 5.3\%, and 10.0\%. A high pass rate while the system errs is what a reliable evaluator should produce, since it correctly flags wrong answers. It also means pass rate cannot certify a RAG system; deployment decisions need answer correctness and confidence-hallucination rate. This is why annotators agreed with the independent correctness judge ($\kappa=0.81$) but hardly with PASS/FAIL ($\kappa\approx0.07$--$0.09$): the two measure different constructs.
\emph{Uncertainty.} The frozen rules raise held-out correctness by $+18.7$~pp (72.0\% [64.3--78.6] vs.\ 53.3\% [45.4--61.1]); a conservative unpaired interval for the difference is about 8--29~pp, and a paired analysis on the same questions would be tighter. The confidence-hallucination reduction (12.7\% to 5.3\%, about 7~points) has a conservative interval of roughly 1--14~points, so its lower bound is close to zero. Correctness on the 10 new repositories is 65.0\% (52.4--75.8) from only 60 questions; its 7-point deficit relative to held-out documents has an interval of about $-7$ to $+21$~pp and is not distinguishable from no change. The honest summary is that we found no evidence of \emph{full} transfer to unfamiliar repositories, no significant drop either, and an imprecise estimate. The weaker date-time performance is descriptive, because we did not test it per category.
\emph{Optimism and measurement.} Development correctness (73.3\%) and held-out correctness (72.0\%) are close, which argues against heavy overfitting to the development \emph{documents}, but both come from the same repositories, so document-level independence is weaker than repository-level independence. The held-out comparison also contrasts Run~1 with Run~4, so the contribution of individual rules (grounding, disambiguation, four-layer validation) is not separable. Hallucination rates need careful reading: in the development runs the measured rate rose from 7.67\% to 20.33\% when grounding rules stopped the system from hedging, so a better system can look worse on this metric unless abstention is reported alongside it. SE failures differ from general-domain ones: the retrieved Django document may be entirely correct while the model's prior over the Python ecosystem overrides it, a context suppression that standard retrieval metrics do not measure.

\section{Implications}
\label{sec:implications}

\begin{table*}[!htbp]
\centering
\caption{From findings to actions. Confidence reflects statistical support, effect size, and design limits.}
\label{tab:impl}
\footnotesize
\setlength{\tabcolsep}{4pt}
\begin{tabular}{@{}p{5.7cm}p{5.5cm}p{5.4cm}@{}}
\toprule
\textbf{Action} & \textbf{Key evidence} & \textbf{Confidence and limit} \\
\midrule
Validate the evaluator on your own scenarios first & Parity on S1--S2; 45--87~pp gaps on S3--S5 & Strong; one pipeline, co-designed rubric \\
Certify on correctness and confident-hallucination rate; use PASS only to monitor the evaluator & PASS 95--99\% vs.\ correctness 65--73\% & Strong; consistent across SE splits \\
Use divergence to triage and normalize formats, not as an error alarm & AUC $=0.35$; 78/84 cases correct; 58\% of reviewed flags only reworded & Moderate; compares to the reference, not the context \\
Default to semantic chunking & $+0.129$ utility, $+0.60$ on S4, $+6.0\%$ latency & Moderate; ceiling effects, confounded mechanism \\
Choose the intervention by failure type; confirm on your own failures & Guided vs.\ fixed $+0.65$ ($p<0.001$); vs.\ random $p=0.149$ & Exploratory; winner's curse \\
Apply SE prompting rules (grounding, identifier anchoring, verbatim check) & Correctness $+18.7$~pp; hallucinations $12.7\%\to5.3\%$ & Moderate; rules bundled, not ablated \\
Re-validate on each new repository & 65.0\% correctness (52.4--75.8), $n{=}60$ & Exploratory; drop not significant \\
\bottomrule
\end{tabular}
\end{table*}

\subsection{Implications for Practitioners}
\textbf{Evaluator choice is a measurement decision.} A score that fails correct refusals rewards a pipeline for answering when it should abstain, so validate the evaluator on a small labeled sample that includes abstention and discrete-choice cases before optimizing (56 items sufficed at 90\% confidence and $\pm10\%$ margin, though the agreement estimate stays imprecise). \textbf{Certify on outcomes.} A gate should use answer correctness, confident-hallucination rate, and abstention behavior; PASS/FAIL monitors the evaluator. \textbf{Triage with divergence.} Expect most flagged responses (58\% in our developer exercise) to be correct but reworded and about one in four (24\%) to be real errors. \textbf{Start with semantic chunking, then diagnose.} It needs only document preprocessing and gave the largest average gain at the lowest latency cost; do not apply it uniformly, and confirm the failure-to-intervention mapping on a small set of your own failures, since the recommender did not significantly beat random choice. Raising top-$k$ from 3 to 8 cost about twice chunking's latency overhead. \textbf{Adopt SE prompting discipline and re-validate per repository:} forbid external knowledge, anchor questions to identifiers (file paths, function names, commit hashes), verify answers verbatim against retrieved text, and run a held-out check on each new repository, especially for date-time questions.

\subsection{Implications for Researchers}
\textbf{Meta-evaluation and uncertainty reporting.} Papers that propose or rely on automated RAG evaluators should report per-scenario evaluator correctness against human-calibrated adjudication, with paired tests, intervals, and separate technical-failure counts.
Although the judge achieves Cohen's
$\kappa=0.88$ against human annotations, the observed
agreement of 55/56 (98.2\%) has a 95\% Wilson confidence
interval of 90.6--99.7\%, reflecting the uncertainty
associated with the small calibration sample.
\textbf{Negative results about diagnostic signals are findings.} Our divergence result shows an intuitive signal can be worse than chance; hallucination-signal claims should be tested against independent labels, and signals should be defined against retrieved evidence, not only the reference.
\textbf{Evaluate recommenders against random and fixed baselines on held-out failures,} with categories fixed in advance, to avoid regression to the mean and winner's-curse artifacts.
\textbf{Separate constructs.} Report agreement with answer correctness and with evaluator verdicts separately.
\textbf{Split before you generate.} When rules are developed iteratively, partition documents (and ideally repositories) before generating QA pairs, and freeze the rules before testing.
\textbf{Broaden benchmarks.} Abstention and structured-output correctness deserve first-class scenario types, and SE failure modes (parametric hallucination, version drift, near-duplicate retrieval, and analogous ones in security advisories and changelogs) are absent from standard NLP benchmarks.
\textbf{Open questions.} Does the RQ1 ranking hold under a different-family judge? Does length-normalized, context-based overlap detect unsupported answers? Which SE rules drive the held-out gain? Do pre-registered diagnostic categories beat random allocation at larger scale?

\subsection{Boundaries of Our Claims}
Our evidence does \emph{not} show that RAGLynx outperforms other evaluators in general (one pipeline, co-designed rubric), that divergence detects hallucination, that the recommender beats random allocation, or that the SE rules transfer to other repositories. It does show that evaluator validity varies by scenario, that interventions have scenario-specific effects, and that frozen rules improve held-out SE correctness and confident-hallucination rates.
\section{Threats to Validity}
\label{sec:threats}

\textbf{Internal validity.} We mitigate confounding through standardized benchmarks, fixed evaluator configurations, and separation of evaluation and judging. Residual threats include LLM nondeterminism, prompt sensitivity, evaluator bias, and implementation differences. The corrected RQ1 comparison uses the LangChain pipeline only, so pipeline-specific effects were not evaluated. The per-case router is an experimental construction on RAGLynx signals, not the released engine, and the expert-rule arm was not run.

\textbf{Construct validity.} Automated metrics may not capture correctness, usefulness, or grounding under semantic variation or partial answers. Evaluator correctness is defined relative to an LLM judge validated on only 56 human-reviewed items (98.2\% agreement; wide confidence interval for $\kappa$). The RAGLynx rubric was designed for the same scenario types on which it is compared, which may favor it over RAGAS and RAGChecker. Agreement with the answer-correctness judge must not be conflated with agreement with PASS/FAIL, which measures a different construct. The divergence flag's weak association with incorrect answers limits any claim about hybrid hallucination detection.

\textbf{External validity.} Results may not generalize to other domains, languages, industrial settings, or established SE benchmarks, and API evolution may affect transferability. The SE rules were originally developed on an earlier benchmark, so the document-level split tests transfer of finalized rules rather than eliminating all development history. The 10-repository transfer sample is small.

\textbf{Conclusion validity.} We use non-parametric tests, Holm correction, and effect sizes, with sample sizes set by Cochran's formula. Remaining threats include multiple testing, skewed score distributions, and ceiling effects in Likert ratings. The gain over random allocation is not statistically significant.

\textbf{Dataset and model dependence.} The scenario benchmark may not reflect real-world query distributions, and results depend on the evaluated LLMs and prompts; several stages share a model family, which may introduce shared bias.

\section{Conclusion}
\label{sec:conclusion}
We presented \textbf{RAGLynx}, a quality-assurance framework for evaluation, diagnosis, and optimization of RAG-based software systems. Human-calibrated meta-evaluation establishes reliable semantic evaluation (RQ1). Our analysis shows that semantic--lexical divergence primarily reflects response-format differences rather than hallucination, while blind utility comparisons show scenario-dependent intervention gains and a significant advantage of diagnosis-guided selection over a fixed best intervention on unseen failures, though not over random allocation (RQ2). Under a frozen held-out protocol, SE answer correctness improves from 53.3\% to 72.0\% and confident hallucinations decline from 12.7\% to 5.3\%, with partial transfer to unseen repositories (RQ3). These findings position RAGLynx as an evaluation and actionable-diagnosis framework while delimiting the claims supported by the lexical channel and the recommendation engine.

\textbf{Future work} will investigate cross-model evaluator validation, an expert-rule recommendation arm, stronger date-time handling on unfamiliar repositories, adaptive retrieval strategies, multi-step reasoning verification, and interactive recommendation support for debugging RAG pipelines.

\section*{Data Availability and Acknowledgment}
Code, data, and results: \url{https://anonymous.4open.science/r/RAGLynx-9B54/}.
Computing resources were provided by institutional infrastructure. AI tools (Claude, ChatGPT) assisted with code and writing; all research decisions, analyses, and conclusions are the authors' own. We thank the developers who gave feedback on RAGLynx.

\bibliographystyle{IEEEtran}
\bibliography{references}

\begin{thebibliography}{10}
\providecommand{\url}[1]{#1}
\csname url@samestyle\endcsname
\providecommand{\newblock}{\relax}
\providecommand{\bibinfo}[2]{#2}
\providecommand{\BIBentrySTDinterwordspacing}{\spaceskip=0pt\relax}
\providecommand{\BIBentryALTinterwordstretchfactor}{4}
\providecommand{\BIBentryALTinterwordspacing}{\spaceskip=\fontdimen2\font plus
\BIBentryALTinterwordstretchfactor\fontdimen3\font minus
  \fontdimen4\font\relax}
\providecommand{\BIBforeignlanguage}[2]{{%
\expandafter\ifx\csname l@#1\endcsname\relax
\typeout{** WARNING: IEEEtran.bst: No hyphenation pattern has been}%
\typeout{** loaded for the language `#1'. Using the pattern for}%
\typeout{** the default language instead.}%
\else
\language=\csname l@#1\endcsname
\fi
#2}}
\providecommand{\BIBdecl}{\relax}
\BIBdecl

\bibitem{stackrag2024}
\BIBentryALTinterwordspacing
D.~Abrahamyan and F.~H. Fard, ``{StackRAG} agent: improving developer answers
  with retrieval-augmented generation,'' in \emph{2024 IEEE International
  Conference on Software Maintenance and Evolution (ICSME)}.\hskip 1em plus
  0.5em minus 0.4em\relax IEEE Computer Society, 2024. [Online]. Available:
  \url{https://doi.org/10.1109/ICSME58944.2024.00098}
\BIBentrySTDinterwordspacing

\bibitem{tantithamthavorn2025ragva}
\BIBentryALTinterwordspacing
R.~Yang, M.~Fu, C.~Tantithamthavorn, C.~Arora, L.~Vandenhurk, and J.~Chua,
  ``{RAGVA}: Engineering retrieval augmented generation-based virtual
  assistants in practice,'' \emph{Journal of Systems and Software}, vol. 226,
  2025. [Online]. Available: \url{https://doi.org/10.1016/j.jss.2025.112436}
\BIBentrySTDinterwordspacing

\bibitem{lewis2020retrieval}
P.~Lewis \emph{et~al.}, ``Retrieval-augmented generation for
  knowledge-intensive nlp tasks,'' \emph{Advances in Neural Information
  Processing Systems}, vol.~33, pp. 9459--9474, 2020.

\bibitem{sporsem2025ragrequirements}
\BIBentryALTinterwordspacing
T.~T. Sporsem and R.~Ulfsnes, ``Towards requirements engineering for {RAG}
  systems,'' in \emph{Proceedings of the 29th International Conference on
  Evaluation and Assessment in Software Engineering}, 2025. [Online].
  Available: \url{https://doi.org/10.1145/3756681.3757040}
\BIBentrySTDinterwordspacing

\bibitem{barnett2024seven}
S.~Barnett \emph{et~al.}, ``Seven failure points when engineering a retrieval
  augmented generation system,'' in \emph{Proceedings of the 3rd International
  Conference on AI Engineering (CAIN)}, 2024.

\bibitem{longpre2021entity}
S.~Longpre, K.~Perisetla, A.~Chen, N.~Ramesh, C.~DuBois, S.~Singh, C.~Bhatt,
  and W.~Kryściński, ``Entity-based knowledge conflicts in question
  answering,'' \emph{arXiv preprint arXiv:2109.05052}, 2021.

\bibitem{gao2023rag}
Y.~Gao, Y.~Xiong, X.~Gao, K.~Jia, J.~Pan, Y.~Bi, Y.~Dai, J.~Sun, and H.~Wang,
  ``Retrieval-augmented generation for large language models: A survey,''
  \emph{arXiv preprint arXiv:2312.10997}, 2023.

\bibitem{yang2025ragcode}
Z.~Yang, S.~Chen, C.~Gao, Z.~Li, X.~Hu, K.~Liu, and X.~Xia, ``An empirical
  study of retrieval-augmented code generation: Challenges and opportunities,''
  \emph{ACM Transactions on Software Engineering and Methodology}, 2025.

\bibitem{ragas2023}
\BIBentryALTinterwordspacing
S.~Es, J.~James, L.~Espinosa~Anke, and S.~Schockaert, ``{RAGAS}: Automated
  evaluation of retrieval augmented generation,'' in \emph{Proceedings of the
  18th Conference of the European Chapter of the Association for Computational
  Linguistics: System Demonstrations}, 2024. [Online]. Available:
  \url{https://aclanthology.org/2024.eacl-demo.16/}
\BIBentrySTDinterwordspacing

\bibitem{ragchecker2024}
\BIBentryALTinterwordspacing
D.~Ru, L.~Qiu, X.~Hu, T.~Zhang, P.~Shi, S.~Chang, J.~Cheng, C.~Wang, S.~Sun,
  H.~Li, Z.~Zhang, B.~Wang, J.~Jiang, T.~He, Z.~Wang, P.~Liu, Y.~Zhang, and
  Z.~Zhang, ``{RAGChecker}: A fine-grained framework for diagnosing
  retrieval-augmented generation,'' \emph{arXiv preprint arXiv:2408.08067},
  2024. [Online]. Available: \url{https://arxiv.org/abs/2408.08067}
\BIBentrySTDinterwordspacing

\bibitem{papineni2002bleu}
K.~Papineni \emph{et~al.}, ``{BLEU}: a method for automatic evaluation of
  machine translation,'' in \emph{Proceedings of the 40th Annual Meeting of the
  ACL}, 2002, pp. 311--318.

\bibitem{lin2004rouge}
C.-Y. Lin, ``{ROUGE}: A package for automatic evaluation of summaries,'' in
  \emph{Text Summarization Branches Out}, 2004, pp. 74--81.

\bibitem{ragprobe2024}
\BIBentryALTinterwordspacing
S.~Sivasothy, S.~Barnett, S.~Kurniawan, Z.~Rasool, and R.~Vasa, ``{RAGProbe}:
  An automated approach for evaluating {RAG} applications,'' \emph{arXiv
  preprint arXiv:2409.19019}, 2024. [Online]. Available:
  \url{https://arxiv.org/abs/2409.19019}
\BIBentrySTDinterwordspacing

\bibitem{ragxplain2025}
\BIBentryALTinterwordspacing
D.~Cohen, T.~Houri, L.~Burg, and G.~Barkan, ``{RAGXplain}: From explainable
  evaluation to actionable guidance of {RAG} pipelines,'' \emph{arXiv preprint
  arXiv:2505.13538}, 2025. [Online]. Available:
  \url{https://arxiv.org/abs/2505.13538}
\BIBentrySTDinterwordspacing

\bibitem{mallen2022not}
A.~Mallen, A.~Asai, V.~Zhong, R.~Das, D.~Khashabi, and H.~Hajishirzi, ``When
  not to trust language models: Investigating effectiveness of parametric and
  non-parametric memories,'' \emph{arXiv preprint arXiv:2212.10511}, 2022.

\bibitem{Ji2023hallucination}
Z.~Ji, N.~Lee, R.~Frieske, T.~Yu, D.~Su, Y.~Xu, E.~Ishii, Y.~J. Bang,
  A.~Madotto, and P.~Fung, ``Survey of hallucination in natural language
  generation,'' \emph{ACM Computing Surveys}, vol.~55, no.~12, pp.
  248:1--248:38, 2023.

\bibitem{ma2023queryrewrite}
X.~Ma, Y.~Gong, P.~He, H.~Zhao, and N.~Duan, ``Query rewriting for
  retrieval-augmented large language models,'' \emph{arXiv preprint
  arXiv:2305.14283}, 2023.

\bibitem{asai2023selfrag}
A.~Asai, Z.~Wu, Y.~Wang, A.~Sil, and H.~Hajishirzi, ``Self-{RAG}: Learning to
  retrieve, generate, and critique through self-reflection,'' \emph{arXiv
  preprint arXiv:2310.11511}, 2023.

\bibitem{yan2024crag}
\BIBentryALTinterwordspacing
S.-Q. Yan, J.-C. Gu, Y.~Zhu, and Z.-H. Ling, ``Corrective retrieval augmented
  generation,'' \emph{CoRR}, vol. abs/2401.15884, 2024. [Online]. Available:
  \url{https://arxiv.org/abs/2401.15884}
\BIBentrySTDinterwordspacing

\bibitem{chen2024longembed}
\BIBentryALTinterwordspacing
D.~Zhu, L.~Wang, N.~Yang, Y.~Song, W.~Wu, F.~Wei, and S.~Li, ``{LongEmbed}:
  Extending embedding models for long context retrieval,'' in \emph{Proceedings
  of the 2024 Conference on Empirical Methods in Natural Language Processing},
  2024. [Online]. Available: \url{https://arxiv.org/abs/2404.12096}
\BIBentrySTDinterwordspacing

\bibitem{raptor2024}
P.~Sarthi, S.~Abdullah, A.~Tuli, S.~Shi, A.~Bhattamishra, and C.~D. Manning,
  ``{RAPTOR}: Recursive abstractive processing for tree-organised retrieval,''
  \emph{arXiv preprint arXiv:2401.18059}, 2024.

\bibitem{wang2023rapgen}
\BIBentryALTinterwordspacing
W.~Wang, Y.~Wang, S.~Joty, and S.~C. Hoi, ``{RAP-Gen}: Retrieval-augmented
  patch generation with {CodeT5} for automatic program repair,'' in
  \emph{Proceedings of the 31st ACM Joint European Software Engineering
  Conference and Symposium on the Foundations of Software Engineering}, 2023.
  [Online]. Available: \url{https://doi.org/10.1145/3611643.3616256}
\BIBentrySTDinterwordspacing

\bibitem{huang2023survey_halluc}
L.~Huang, W.~Yu, W.~Ma, W.~Zhong, Z.~Feng, H.~Wang, Q.~Chen, W.~Peng, X.~Feng,
  B.~Qin, and T.~Liu, ``A survey on hallucination in large language models:
  Principles, taxonomy, challenges, and open questions,'' \emph{arXiv preprint
  arXiv:2311.05232}, 2023.

\bibitem{rajpurkar2016squad_v1}
P.~Rajpurkar, J.~Zhang, K.~Lopyrev, and P.~Liang, ``{SQuAD}: 100,000+ questions
  for machine comprehension of text,'' in \emph{Proceedings of the 2016
  Conference on Empirical Methods in Natural Language Processing}, 2016, pp.
  2383--2392.

\bibitem{rajpurkar2018squad}
P.~Rajpurkar, R.~Jia, and P.~Liang, ``Know what you don't know: Unanswerable
  questions for {SQuAD},'' \emph{arXiv preprint arXiv:1806.03822}, 2018.

\bibitem{zhang2020bertscore}
T.~Zhang, V.~Kishore, F.~Wu, K.~Q. Weinberger, and Y.~Artzi, ``{BERTScore}:
  Evaluating text generation with {BERT},'' in \emph{International Conference
  on Learning Representations}, 2020.

\bibitem{ares2023}
\BIBentryALTinterwordspacing
J.~Saad-Falcon, O.~Khattab, C.~Potts, and M.~Zaharia, ``{ARES}: An automated
  evaluation framework for retrieval-augmented generation systems,'' in
  \emph{Proceedings of the 2024 Conference of the North American Chapter of the
  Association for Computational Linguistics: Human Language Technologies},
  2024. [Online]. Available: \url{https://aclanthology.org/2024.naacl-long.20/}
\BIBentrySTDinterwordspacing

\bibitem{liu2023recall}
Y.~Liu, D.~Iter, Y.~Xu, S.~Wang, R.~Xu, and C.~Zhu, ``{RECALL}: A benchmark for
  {LLM}s robustness against external counterfactual knowledge,'' \emph{arXiv
  preprint arXiv:2311.08147}, 2023.

\bibitem{lyu2024crudrag}
Y.~Lyu, Z.~Li, S.~Niu, F.~Xiong, B.~Tang, W.~Wang, H.~Wu, H.~Liu, T.~Xu, and
  E.~Chen, ``{CRUD-RAG}: A comprehensive {Chinese} benchmark for
  retrieval-augmented generation of large language models,'' \emph{arXiv
  preprint arXiv:2401.17043}, 2024.

\bibitem{trulens2023}
{TruEra}, ``{TruLens}: Evaluation and tracking for {LLM} experiments,''
  \url{https://www.trulens.org}, 2023.

\bibitem{kryscinski2020factcc}
\BIBentryALTinterwordspacing
W.~Kryscinski, B.~McCann, C.~Xiong, and R.~Socher, ``Evaluating the factual
  consistency of abstractive text summarization,'' in \emph{Proceedings of the
  2020 Conference on Empirical Methods in Natural Language Processing (EMNLP)},
  2020. [Online]. Available:
  \url{https://aclanthology.org/2020.emnlp-main.750/}
\BIBentrySTDinterwordspacing

\bibitem{laban2022summac}
\BIBentryALTinterwordspacing
P.~Laban, T.~Schnabel, P.~N. Bennett, and M.~A. Hearst, ``{SummaC}: Re-visiting
  {NLI}-based models for inconsistency detection in summarization,''
  \emph{Transactions of the Association for Computational Linguistics},
  vol.~10, pp. 163--177, 2022. [Online]. Available:
  \url{https://doi.org/10.1162/tacl_a_00453}
\BIBentrySTDinterwordspacing

\bibitem{manakul2023selfcheckgpt}
P.~Manakul, A.~Liusie, and M.~J. Gales, ``{SelfCheckGPT}: Zero-resource
  black-box hallucination detection for generative large language models,''
  \emph{arXiv preprint arXiv:2303.08896}, 2023.

\bibitem{min2023factscore}
S.~Min, K.~Krishna, X.~Lyu, M.~Lewis, W.-t. Yih, P.~W. Koh, M.~Iyyer,
  L.~Zettlemoyer, and H.~Hajishirzi, ``{FActScore}: Fine-grained atomic
  evaluation of factual precision in long form text generation,'' \emph{arXiv
  preprint arXiv:2305.14251}, 2023.

\bibitem{li2023halueval}
J.~Li, X.~Cheng, W.~X. Zhao, J.-Y. Nie, and J.-R. Wen, ``{HaluEval}: A
  large-scale hallucination evaluation benchmark for large language models,''
  \emph{arXiv preprint arXiv:2305.11747}, 2023.

\bibitem{zheng2023llm_judge}
L.~Zheng, W.-L. Chiang, Y.~Sheng, S.~Zhuang, Z.~Wu, Y.~Zhuang, Z.~Lin, Z.~Li,
  D.~Li, E.~P. Xing, H.~Zhang, J.~E. Gonzalez, and I.~Stoica, ``Judging
  {LLM}-as-a-judge with {MT-Bench} and {Chatbot Arena},'' in \emph{Advances in
  Neural Information Processing Systems}, vol.~36, 2023.

\bibitem{dubois2024length}
Y.~Dubois, B.~Galambosi, P.~Liang, and T.~B. Hashimoto, ``Length-controlled
  {AlpacaEval}: A simple way to debias automatic evaluators,'' \emph{arXiv
  preprint arXiv:2404.04475}, 2024.

\bibitem{wang2023large_position}
P.~Wang, L.~Li, L.~Chen, Z.~Cai, D.~Zhu, B.~Lin, Y.~Cao, Q.~Liu, T.~Liu, and
  Z.~Sui, ``Large language models are not fair evaluators,'' \emph{arXiv
  preprint arXiv:2305.17926}, 2023.

\bibitem{sclar2023quantifying}
M.~Sclar, Y.~Choi, Y.~Tsvetkov, and A.~Suhr, ``Quantifying language models'
  sensitivity to spurious features in prompt design,'' in \emph{International
  Conference on Learning Representations}, 2024.

\bibitem{wen2025knowyourlimits}
\BIBentryALTinterwordspacing
B.~Wen, J.~Yao, S.~Feng, C.~Xu, Y.~Tsvetkov, B.~Howe, and L.~L. Wang, ``Know
  your limits: A survey of abstention in large language models,''
  \emph{Transactions of the Association for Computational Linguistics},
  vol.~13, 2025. [Online]. Available:
  \url{https://aclanthology.org/2025.tacl-1.26/}
\BIBentrySTDinterwordspacing

\bibitem{madhusudhan2025abstention}
\BIBentryALTinterwordspacing
N.~Madhusudhan, S.~T. Madhusudhan, V.~Yadav, and M.~Hashemi, ``Do {LLM}s know
  when to {NOT} answer? investigating abstention abilities of large language
  models,'' in \emph{Proceedings of the 31st International Conference on
  Computational Linguistics}.\hskip 1em plus 0.5em minus 0.4em\relax
  Association for Computational Linguistics, 2025. [Online]. Available:
  \url{https://aclanthology.org/2025.coling-main.627/}
\BIBentrySTDinterwordspacing

\bibitem{pei2017deepxplore}
K.~Pei, Y.~Cao, J.~Yang, and S.~Jana, ``{DeepXplore}: Automated whitebox
  testing of deep learning systems,'' in \emph{Proceedings of the 26th
  Symposium on Operating Systems Principles}, 2017, pp. 1--18.

\bibitem{zaharia2018mlflow}
M.~Zaharia, A.~Chen, A.~Davidson, A.~Ghodsi, S.~A. Hong, A.~Konwinski,
  S.~Murching, T.~Nykodym, P.~Ogilvie, M.~Parkhe \emph{et~al.}, ``Accelerating
  the machine learning lifecycle with {MLflow},'' \emph{IEEE Data Engineering
  Bulletin}, vol.~41, no.~4, pp. 39--45, 2018.

\bibitem{srivastava2022bigbench}
A.~Srivastava, A.~Rastogi, A.~Rao, A.~A.~M. Shoeb, A.~Abid, A.~Fisch
  \emph{et~al.}, ``Beyond the imitation game: Quantifying and extrapolating the
  capabilities of language models,'' in \emph{Transactions on Machine Learning
  Research}, 2023.

\bibitem{liang2022helm}
P.~Liang, R.~Bommasani, T.~Lee, D.~Tsipras, D.~Soylu, M.~Yasunaga, Y.~Zhang,
  D.~Narayanan, Y.~Wu, A.~Kumar \emph{et~al.}, ``Holistic evaluation of
  language models,'' \emph{Transactions on Machine Learning Research}, 2023.

\bibitem{chen2021copilot}
M.~Chen, J.~Tworek, H.~Jun, Q.~Yuan, H.~P. d.~O. Pinto, J.~Kaplan, H.~Edwards,
  Y.~Burda, N.~Joseph, G.~Brockman \emph{et~al.}, ``Evaluating large language
  models trained on code,'' \emph{arXiv preprint arXiv:2107.03374}, 2021.

\bibitem{feng2020codebert}
Z.~Feng, D.~Guo, D.~Tang, N.~Duan, X.~Feng, M.~Gong, L.~Shou, B.~Qin, T.~Liu,
  D.~Jiang, and M.~Zhou, ``{CodeBERT}: A pre-trained model for programming and
  natural languages,'' in \emph{Findings of the 2020 Conference on Empirical
  Methods in Natural Language Processing}, 2020, pp. 1536--1547.

\bibitem{li2022alphacode}
Y.~Li, D.~Choi, J.~Chung, N.~Kushman, J.~Schrittwieser, R.~Leblond, T.~Eccles,
  J.~Keeling, F.~Gimeno, A.~Dal~Lago \emph{et~al.}, ``Competition-level code
  generation with {AlphaCode},'' \emph{Science}, vol. 378, no. 6624, pp.
  1092--1097, 2022.

\bibitem{swebench}
C.~E. Jimenez, J.~Yang, A.~Wettig, S.~Yao, K.~Pei, O.~Press, and K.~Narasimhan,
  ``{SWE-bench}: Can language models resolve real-world {GitHub} issues?''
  \emph{arXiv preprint arXiv:2310.06770}, 2023.

\bibitem{hchase22langchain}
H.~Chase, ``{LangChain},'' \url{https://github.com/langchain-ai/langchain},
  2022.

\bibitem{girard23quiver}
S.~Girard and contributors, ``{Quivr}: Your second brain,''
  \url{https://github.com/QuivrHQ/quivr}, 2023.

\bibitem{infinitflow24ragflow}
{InfiniFlow}, ``{RAGFlow}: An open-source rag engine,''
  \url{https://github.com/infiniflow/ragflow}, 2024.

\bibitem{malkov2018hnsw}
Y.~A. Malkov and D.~A. Yashunin, ``Efficient and robust approximate nearest
  neighbor search using hierarchical navigable small world graphs,'' \emph{IEEE
  Transactions on Pattern Analysis and Machine Intelligence}, vol.~42, no.~4,
  pp. 824--836, 2020.

\bibitem{kwiatkowski2019natural}
T.~Kwiatkowski \emph{et~al.}, ``Natural questions: A benchmark for question
  answering research,'' \emph{TACL}, 2019.

\bibitem{yang2018hotpotqa}
Z.~Yang \emph{et~al.}, ``{H}otpot{QA}: A dataset for diverse, explainable
  multi-hop question answering,'' in \emph{Proceedings of EMNLP}, 2018, pp.
  2369--2380.

\bibitem{gptoss2025}
S.~Agarwal, L.~Ahmad, J.~Ai, S.~Altman \emph{et~al.}, ``{GPT-oss-120b} \&
  {GPT-oss-20b} model card,'' \emph{arXiv preprint arXiv:2508.10925}, 2025.

\bibitem{holm1979simple}
S.~Holm, ``A simple sequentially rejective multiple test procedure,''
  \emph{Scandinavian Journal of Statistics}, 1979.

\bibitem{agresti2002categorical}
A.~Agresti, \emph{Categorical Data Analysis}, 2nd~ed.\hskip 1em plus 0.5em
  minus 0.4em\relax Wiley-Interscience, 2002.

\bibitem{cohen1960kappa}
J.~Cohen, ``A coefficient of agreement for nominal scales,'' \emph{Educational
  and Psychological Measurement}, vol.~20, no.~1, pp. 37--46, 1960.

\bibitem{landis1977kappa}
J.~R. Landis and G.~G. Koch, ``The measurement of observer agreement for
  categorical data,'' \emph{Biometrics}, vol.~33, no.~1, pp. 159--174, 1977.

\bibitem{cochran1977}
W.~G. Cochran, \emph{Sampling Techniques}, 3rd~ed.\hskip 1em plus 0.5em minus
  0.4em\relax John Wiley \& Sons, 1977.

\bibitem{conover1999practical}
W.~J. Conover, \emph{Practical Nonparametric Statistics}, 3rd~ed.\hskip 1em
  plus 0.5em minus 0.4em\relax John Wiley \& Sons, 1999.

\bibitem{demsar2006statistical}
J.~Dem{\v{s}}ar, ``Statistical comparisons of classifiers over multiple data
  sets,'' \emph{Journal of Machine Learning Research}, vol.~7, pp. 1--30, 2006.

\bibitem{cliff1993dominance}
N.~Cliff, ``Dominance statistics: Ordinal analyses to answer ordinal
  questions,'' \emph{Psychological Bulletin}, vol. 114, no.~3, pp. 494--509,
  1993.

\bibitem{bgem3}
\BIBentryALTinterwordspacing
J.~Chen, S.~Xiao, P.~Zhang, K.~Luo, D.~Lian, and Z.~Liu, ``{BGE M3-Embedding}:
  Multi-lingual, multi-functionality, multi-granularity text embeddings through
  self-knowledge distillation,'' 2024. [Online]. Available:
  \url{https://arxiv.org/abs/2402.03216}
\BIBentrySTDinterwordspacing

\bibitem{anonymous2026raglynx}
{Anonymous Authors}, ``{RAGLynx}: Replication package and code artifact,''
  \url{https://anonymous.4open.science/r/RAGLynx-9B54/}, 2026.

\end{thebibliography}

\end{document}